\documentclass[singlecolumn,superscriptaddress]{revtex4}
\usepackage[utf8]{inputenc}
\usepackage{empheq}
\usepackage{amsmath}
\usepackage{amsfonts}
\usepackage{amssymb,bm,txfonts}
\usepackage{mathtools}
\usepackage{stmaryrd}
\usepackage{dsfont}
\usepackage{graphicx}
\usepackage[bookmarksnumbered=true]{hyperref}
\usepackage{stackrel}
\usepackage{color}
\usepackage{comment}
\usepackage{xcolor}
\usepackage{enumitem}
\usepackage{moresize}
\usepackage{graphicx}
\usepackage{siunitx}
\usepackage{simplewick}
\usepackage{fancyhdr}

\def \ee{\end{equation}}
\def \be{\begin{equation}}
\def \eea{\end{eqnarray}}
\def \bea{\begin{eqnarray}}

\begin{document}
\title{

A Quantum Gravity in the Schr\"odinger  Picture

}
\author{Benjamin Koch}
\email{benjamin.koch@tuwien.ac.at}
\affiliation{Institut f\"ur Theoretische Physik, Technische Universit\"at Wien, Wiedner Hauptstrasse 8--10, A-1040 Vienna, Austria}
\affiliation{Atominstitut, Technische Universit\"at Wien,  Stadionallee 2, A-1020 Vienna, Austria}
 \affiliation{Pontificia Universidad Cat\'olica de Chile \\ Instituto de F\'isica, Pontificia Universidad Cat\'olica de Chile, \\
Casilla 306, Santiago, Chile}
\author{Ali Riahinia}
\email{ali.riahinia@tuwien.ac.at}
\affiliation{Institut f\"ur Theoretische Physik, Technische Universit\"at Wien, Wiedner Hauptstrasse 8--10, A-1040 Vienna, Austria}
\affiliation{Atominstitut, Technische Universit\"at Wien,  Stadionallee 2, A-1020 Vienna, Austria}

\begin{abstract}
 
Celebrating a century of Erwin
Schrödinger's breakthrough (1926--2026),
we formulate the quantisation of static, spherically symmetric gravity in the Schrödinger picture and derive the evolution of the metric wave function in areal radius. 
This allows us to address  questions like {\it{``How much of a quantum black hole is determined by its mass?''}}
or in other words {\it{``How furry could a supposedly bald black hole possibly be?''}}
We further find that the propagator translates and dilates the spacetime wave function. For Hermite–Gaussian states centred around the classical solution, the mean metric function follows the Schwarzschild–(anti-)de Sitter profile, while the width scales as the inverse radius. Distinct states can therefore share the same classical mass and the same mean metric function $\langle \hat g \rangle$ and yet differ in the higher moments that enter the quantum-corrected geodesic equation.
\end{abstract}
\maketitle
\tableofcontents
\section{Introduction}

Quantum theory and general relativity provide two highly successful, yet conceptually distinct, descriptions of nature. Quantum theory characterises physical systems in terms of states, observables, superposition, and probabilities, while general relativity describes gravitation through the dynamical geometry of spacetime. A central difference concerns the role of time: in conventional quantum mechanics, the evolution of a state is defined relative to an external time parameter, whereas in general relativity the geometry, including its temporal and causal structure, is itself dynamical. Understanding how these descriptions can be reconciled remains one of the principal motivations for research in quantum gravity (QG).

The need for a quantum description of gravity becomes particularly apparent in regimes where strong gravitational fields and quantum effects are expected to be simultaneously relevant, such as the early universe and the vicinity of black-hole singularities. Although quantum field theory on curved spacetime can describe quantum matter propagating on a prescribed gravitational background, it does not by itself account for quantum fluctuations or superpositions of the geometry. A quantum theory of the gravitational field should, at least in an appropriate regime, allow spacetime geometry to be represented by quantum states while reproducing classical general relativity in a suitable limit.

One route towards this objective is canonical quantum gravity, which is closely related to the state-based language of ordinary quantum mechanics. In quantum geometrodynamics, gravitational states are represented by wave functionals of spatial geometry, and the classical gravitational constraints become conditions on these states \cite{DeWitt1967}. This viewpoint has also played an important role in quantum cosmology, including the Hartle--Hawking proposal for the wave function of the universe \cite{HartleHawking1983}. Nevertheless, the resulting Wheeler--DeWitt equation does not have the conventional form of a time-dependent Schr\"odinger equation. The absence of an external evolution parameter is part of the well-known problem of time in canonical quantum gravity.

Several approaches have therefore investigated how a Schr\"odinger-type description can arise in gravitational systems. Semiclassical expansions of the Wheeler--DeWitt framework can yield an approximate Schr\"odinger equation for matter fields evolving relative to a semiclassical gravitational background, together with quantum-gravitational corrections \cite{KieferSingh1991}. Alternatively, deparametrised formulations introduce suitable internal reference variables; for example, a dust field can provide a physical clock and lead formally to a functional Schr\"odinger equation \cite{BrownKuchar1995}. These developments illustrate different ways of recovering a state-evolution picture, although the identification of time and the construction of a satisfactory quantum theory remain dependent on the assumptions of each framework.

In the present work, we pursue a complementary possibility within the Static-Equal-Radius (SER) quantisation of static, spherically symmetric geometries \cite{Koch:2025yuz}. In this symmetry-reduced setting, the areal radius serves as the Hamiltonian evolution parameter, without being identified with the physical time coordinate of the spacetime metric. Previous investigations of SER quantum gravity have primarily used the Heisenberg picture to obtain expectation values of geometric operators. A Schr\"odinger-picture formulation instead places the radial dependence in the quantum state and makes the associated spacetime wave function explicit. This offers a direct way to study superposition, the shape and spreading of quantum states, their fluctuations and correlations, and the consistency of the resulting expectation values. Our aim is not to resolve the general problem of time in quantum gravity, but to establish and investigate a Schr\"odinger-picture description of this reduced gravitational system and to clarify what it reveals beyond the operator-based formulation. A further motivation for the present formulation concerns the way in which information about the quantum state is organised. In the earlier Heisenberg-picture treatment of SER quantum gravity, the radial evolution equations yield expectation values of geometric operators containing integration constants $C_{i,j}$~\cite{Koch:2025yuz}. These constants encode properties of the underlying spacetime state, but some of them cannot be chosen independently. For a collection of moments to represent a physical quantum state, the $C_{i,j}$ must obey the relations implied by positivity, canonical commutation relations, and quantum uncertainty. These (infinitely many) consistency relations must be calculated separately, which becomes increasingly demanding as higher moments and more complicated geometric observables are included. Moreover, given only a finite collection of expectation values, they cannot uniquely identify the state from which they originate or the state into which it will evolve. This is where an explicit Schr\"odinger-picture formulation offers an important practical advantage. Rather than starting with separate expectation values and asking whether they can be attributed to a common quantum state, we start from the spacetime wave function $\Psi(g,r)$. Once an admissible initial wave function and a well-defined radial evolution are specified, the state at other radii is determined within the reduced model. The expectation values, uncertainties, correlations, and higher moments of all well-defined observables can then be calculated from this single state. Their mutual quantum-mechanical consistency follows from the common Hilbert-space representation, instead of having to be imposed as an independent set of conditions on each integration constant. The wave function also retains information about superposition and relative phases that may not be apparent from a restricted set of moments. This state-based viewpoint is especially valuable for applications such as the $q$-desic framework. The motion of a test particle in a quantum spacetime depends on expectation values of geometric combinations, including nonlinear connection operators, rather than only on the mean metric. Consequently, states with the same metric expectation value can still lead to different predictions when their fluctuations and correlations differ. An explicit wave function provides a unified way to compute these quantities and relate them to the quantum geometry that generates them. The central gain is that, once a consistent wave function has been constructed, the hierarchy of quantum observables no longer needs to be specified and checked moment by moment. In this sense, the Schr\"odinger picture provides a more direct and systematic route towards a complete quantum-mechanical characterisation of the static, spherically symmetric gravitational sector considered here than the Heisenberg picture.\\

\subsection{From quantum mechanics to quantum gravity?}
A central feature of quantum mechanics is that the physical properties
of a system are described by operators acting on quantum states.
Instead of assigning definite values to classical observables, one
calculates their expectation values with respect to a state in a
Hilbert space. The same principle can be applied to the gravitational
field, where the classical spacetime metric is replaced by
operator-valued quantities. This provides a possible route towards
describing spacetime itself within a quantum mechanical framework.

A quantum description of gravitational systems can be developed in
different ways, depending on the choice of variables and the
quantisation procedure. In particular, several canonical treatments
of Schwarzschild and Kruskal geometries have been constructed using
metric or connection variables
\cite{Kuchar:1994zk,Bergamin:2004us,Ashtekar:2005qt,
Gambini:2013ooa,Modesto:2008im,Gielen:2025ovv}.
Other investigations have considered quantum gravitational effects
and the interplay between quantum matter and spacetime geometry
\cite{Pipa:2018bui,Davidson:2012dt,Davidson:2014tda,
Kanatchikov:2013xmu,Kanatchikov:2014nua,Kanatchikov:2016neu}.

We employ the
SER quantisation in the Heisenberg picture introduced in
Ref.~\cite{Koch:2025yuz}. This approach provides a canonical
quantisation of the static, spherically symmetric sector of
general relativity, in which the areal radius serves as the
evolution parameter. It is therefore particularly suitable for
studying how conventional quantum mechanical concepts can be
formulated for quantum spacetime.
An important distinction from classical GR arises because the expectation
value of a nonlinear function of an operator does not
generally coincide with the same function evaluated at
the expectation value. Consequently, quantum correlations
and fluctuations can influence the effective geometry even
when the expectation value of the metric approaches a
classical solution.

The expectation values of quantum operators form the basis for any quantitative prediction in quantum theory.
Our Heisenberg formulation provides a direct
method for calculating expectation values of gravitational operators.
However, this method  does not
necessarily make the structure of the underlying quantum state explicit. 
In ordinary quantum mechanics this is achieved by an alternative description:
the
Schr\"odinger picture, where the physical evolution
is carried by the quantum state $|\psi\rangle$, while
the operators are taken to be
independent of the evolution (parameter unless they have
explicit parameter dependence).

Thus, it would both be 
efficient and instructive to find a SER quantisation in the Schr\"odinger picture. However, a naive transition from the Heisenberg picture to the Schr\"odinger picture
fails because in our case the Hamiltonian itself depends strongly on the evolution parameter $r$.

\subsection{Research questions}
\label{sec_Hypo}

With the calculation of quantum Expectation Values (EVs) in the Heisenberg picture mentioned in the previous subsection, one can already address several practical problems. 
Proceeding this way, one does however lack the an intuitional understanding of the quantum state. In non-relativistic quantum mechanics, such an understanding is, as emphasized in the first section, provided in an elegant and natural way by the wave function $\Psi(x)$ in the Schr\"odinger picture.
This formulation has the further advantage that the self-consistency relations which otherwise have to be checked one-by one are automatically fulfilled.

Given this context, the research questions of this paper are: \\
\begin{itemize}
    \item[Q1)] {\it{Is it possible to find a fully self-consistent formulation of SER quantum gravity in the Schr\"odinger picture?}}
    \item[Q2)] {\it{Can the quantum state of a Schwarzschild black hole encode information beyond its mass? If so, 
    how could we extract
    such state-dependent information?}}
\end{itemize}

\section{Setting the stage}\label{sec_2}

In this section we present the theoretical and conceptual ingredients
that will be utilised to answer our research questions. 
Before doing so, let's begin with a provocative statement
that puts our effort in question, before we even start:\\
``{\it Extrapolating the current trend of AI revolutions, it is conceivable that the long standing problem of formulating a self-consistent quantum theory of gravity will be solved. So why should we, given our limited resources in terms of tokens, actually bother?''}

Our motivation to continue our research in the field is the following:\\
``{\it Yes, a self-consistent theory of QG is likely to be found.
Even more,  we might be ``flooded'' with numerous such theories. Then, the problem would be 
to decide, which of these candidate theories (if any) actually describes nature.
To decide this, we need predictions, tests, measurements, and observations. 
An important class of such observables is the motion of test particles in a quantum-gravitational background and that's where we hope to be able to provide further contributions.}''

\subsection{A bridge between quantum gravity and observations}
\label{sec:importance_evs}

In classical general relativity, freely falling particles follow geodesics determined by the spacetime connection. The framework of $q$-desics extends this construction by retaining the operator structure of the geometric quantities during the derivation of the equations of motion and taking their expectation values only at the final stage~\cite{Koch:2025qzv}. The resulting trajectories are governed by the so-called $q$-desic equations.
When written in terms of the proper time of the test particle
\be
c^2d\tau^2= \langle \hat n^2 \hat g\rangle c^2dt^2-\left\langle \frac{1}{\hat g}\right\rangle dr^2-
r^2 d\theta^2 - r^2 \sin^2(\theta) d\phi^2,
\ee 
these equations for the proper velocities
    \be 
    U^\mu = \frac{dx^\mu}{d\tau},\quad x^0=ct \quad {\text{with}}\quad U^\mu \langle g_{\mu \nu}\rangle U^\nu=c^2,
    \ee
read
\be\label{eq_Proptqdesic}
\frac{d U^\mu}{d\tau}=
-\Gamma^\mu_{\alpha \beta}(\langle \hat g_{..} \rangle) U^\alpha U^\beta
-\Delta^\nu_{\alpha \beta}U^\alpha U^\beta(\delta_\nu^\mu-\frac{U_\nu U^\mu}{c^2}),
\ee
where we define
\be
\langle\Gamma^\mu_{\alpha \beta}( \hat g_{..} )\rangle =\Gamma^\mu_{\alpha \beta}(\langle \hat g_{..} \rangle)
+ \Delta^\mu_{\alpha \beta}.
\ee
Now, if we are able to calculate the EVs appearing in this equation, using whatever theory of QG, we 
can insert the results into
(\ref{eq_Proptqdesic}) and predict how it affects the motion of test particles.
These predictions can then be compared with their classical counterpart and to observational data,
contributing to the quest
of finding a physically viable theory of QG. For further related formulations on particle motion in the context of quantum gravity see \cite{Meza-Dominguez:2026ily,Koch:2026jpm,Pipa:2018bui,Kanatchikov:2025tlm,Piazza:2022amf,Dalvit:1999wd,Parikh:2020kfh,Balsells:2024lpl,Mieling:2025iyd,Singh:2026dyn}.

For static spherically symmetric backgrounds the equations (\ref{eq_Proptqdesic}) simplify to 
\be\label{eq_GeodSym}
\left(
\begin{array}{c}
   \dot  U^0  \\
   \dot  U^r\\
   \dot  U^\theta\\
   \dot  U^\phi
\end{array}
\right)
=
\left(
\begin{array}{c}
-\langle \hat g'/(\hat g)\rangle U^r U^0-\frac{\dot \omega}{\omega}U^0\\
(U^r)^2 \langle\hat g'/(2 \hat g)\rangle+\left\langle\hat g\left(r (U^\theta)^2+r \sin^2\theta (U^\phi)^2-  \hat n^2 \hat g' (U^0)^2/2 \right)\right\rangle-\frac{\dot \omega}{\omega}U^r\\
- 2 U^r U^\theta /r + \cos \theta \sin \theta (U^\phi)^2-\frac{\dot \omega}{\omega}U^\theta\\
- 2(U^r U^\phi+ r \cot \theta U^\theta U^\phi)/r-\frac{\dot \omega}{\omega}U^\phi
\end{array}
\right),
\ee
with
\be
\frac{d \omega/d\tau}{\omega}=\frac{\dot \omega}{\omega}=
-\frac{U^0 U^0 U^r}{c^2} \Delta^r_{00}
\langle \hat g_{rr}\rangle.
\ee
This equation involves
EVs of connection operators. These operators contain nonlinear products and, in some cases, inverse metric operators.
Thus, they can be different from their classical counterparts.
The distinction can retain information about quantum correlations and fluctuations that would be lost in a purely average-metric description. 
Now, we turn to a method that, to the best of our knowledge, provides the first concrete calculations of the EVs in (\ref{eq_GeodSym}).

\subsection{SER Quantum Gravity in the Heisenberg picture}

The starting point is the Einstein--Hilbert action including a
cosmological constant,
\begin{equation}
S_{\mathrm{GR}} =
\frac{c^3}{16\pi G}
\int d^4x\,\sqrt{-g}\,(R+2\Lambda),
\label{eq:intro_EH}
\end{equation}
where $R$ denotes the Ricci scalar, $G$ is Newton's
gravitational constant, and $\Lambda$ is the cosmological
constant.
Restricting the geometry to static and spherically symmetric
configurations, the line element can be expressed as
\begin{equation}
ds^2 =
n^2(r)g(r)\,c^2dt^2
-\frac{dr^2}{g(r)}
-r^2d\theta^2
-r^2\sin^2\theta\,d\phi^2.
\label{eq:intro_metric}
\end{equation}
The functions $n(r)$ and $g(r)$ characterise the radial
dependence of the metric.
The work discussed here, is part of a recent regained interest in the non trivial properties of such symmetry reduced quantum spacetimes~\cite{Livine:2025soz,Lenzi:2025pmk,Lenzi:2026aay,MenaMarugan:2026cjy,Topaloglou:2026yxx}.
If one is interested in small non-spherical configurations, 
systematic perturbations from spherical symmetry are treated in~\cite{Regge:1957td,Zerilli:1970se,Moncrief:1974am,Lenzi:2026aay,MenaMarugan:2026cjy}.

Substitution of the ansatz  (\ref{eq:intro_metric}) into the gravitational action
reduces the problem to an effective radial system. After
integrating over the coordinates that are absent from the
dynamical functions and performing an integration by parts,
the reduced action takes the general form
\begin{equation}
S_{\mathrm{red}} =
B-\int_{r_i}^{r_f}dr\,
L_{\mathrm{red}}(n,g,\partial_r g;r),
\label{eq:intro_reduced_action}
\end{equation}
where $B$ collects the boundary contributions. For the bulk
dynamics considered here, with fixed boundary data, these
contributions do not affect the local equations of motion.

An important property of the reduced system is that its
Lagrangian is singular. Consequently, not all canonical
variables are independent, and the Hamiltonian description
must be constructed using the theory of constrained systems
\cite{Wipf:1993xg,Faddeev:1988qp}.
Introducing the canonical momenta $p_n$ and $p$ associated
with $n$ and $g$, respectively, one obtains two constraints,
which can be written as
\begin{equation}
\chi_1=p_n\approx 0,
\qquad
\chi_2=\frac{c p}{r}-n\Gamma\approx 0.
\label{eq:intro_constraints}
\end{equation}
Here, $\Gamma=c^5 Z/(2 G_N)$ is a global factor with dimensions of energy, which arises from the time-reparametrization symmetry of the underlying action, where $Z$ is the characteristic time scale of the spherical system under consideration~\cite{Koch:2025yuz}. 
The constraints possess a nonvanishing mutual Poisson
bracket and are therefore second-class.
In this situation, the ordinary Poisson brackets are replaced
by Dirac brackets, allowing the constraints to be imposed
strongly before quantisation
\cite{Dirac:1950pj,dirac2013lectures,Date:2010xr,
Matschull:1996up}.
The constraint relations then imply
\begin{equation}
p_n=0,
\qquad
n=\frac{c p}{r\Gamma}.
\label{eq:intro_reduced_constraints}
\end{equation}
As a result, only one independent canonical pair remains,
namely the metric function $g$ and its conjugate momentum $p$.

The transition to quantum gravity is implemented by promoting
the remaining canonical variables to operators,
\begin{equation}
g\longrightarrow\hat g,
\qquad
p\longrightarrow\hat p,
\label{eq:intro_operators}
\end{equation}
satisfying the canonical commutation relation
\begin{equation}
[\hat g,\hat p]=i\hbar.
\label{eq:intro_commutator}
\end{equation}
The function $n$ is not quantised as an additional independent
degree of freedom. Instead, its operator representation is
determined by the constraint,
\begin{equation}
\hat n=\frac{c\hat p}{r\Gamma}.
\label{eq:intro_n_operator}
\end{equation}
Therefore, the quantum geometry is characterised by the
operator algebra generated by $\hat g$ and $\hat p$.
Within the Einstein--Hilbert truncation, the radial
Hamiltonian governing this system becomes
\begin{equation}
\hat H(r)=
\frac{1-r^2\Lambda}{r}\hat p
-\frac{1}{r}(\hat g\hat p)_W,\qquad [\hat H]=\mathrm{J\,s\,m^{-1}},
\label{eq:intro_Hamiltonian}
\end{equation}
where the subscript $W$ indicates Weyl ordering. In
particular, the symmetric ordering of the product is
\begin{equation}
(\hat g\hat p)_W
=\frac{1}{2}(\hat g\hat p+\hat p\hat g).
\label{eq:intro_Weyl}
\end{equation}
This prescription is important because the canonical
operators do not commute, and their ordering affects
the resulting quantum expressions.

The Hamiltonian and the commutation relation provide the
necessary ingredients for investigating the radial behaviour
of quantum observables. In the Heisenberg picture, this can
be achieved through the evolution of operators and their
expectation values. For an operator $\hat{\mathcal O}$,
the corresponding Ehrenfest relation reads
\begin{equation}
i\hbar\frac{d}{dr}
\langle\hat{\mathcal O}\rangle
=
\left\langle
[\hat{\mathcal O},\hat H]
\right\rangle
+i\hbar
\left\langle
\frac{\partial\hat{\mathcal O}}{\partial r}
\right\rangle.
\label{eq:intro_Ehrenfest}
\end{equation}
Even though the above relation is written for EVs, it can also be used at the operator level, e.g. implying the useful relation
\be\label{eq_gp}
\hat g'= \frac{\hat 1-\hat 1 \Lambda r^2-\hat g}{r}.
\ee
It is important to clarify the interpretation of the
evolution parameter in this construction. 
In SER quantisation, the areal radius $r$ plays the mathematical role
ordinarily assigned to time in the Schr\"odinger equation. In a static
exterior region, this evolution relates quantum states at different
radii and does not imply causal propagation from one radius to another.
The use of a geometrically defined evolution parameter connects SER
quantisation to the broader discussion of relational observables and
quantum reference frames~\cite{Aharonov:1984zz,Rovelli:1990pi,Brown:1994py,Dittrich:2005kc,Giacomini:2017zju,Hohn:2018toe,Kabel:2023jve,delaHamette:2021iwx}.
Its definition follows from the choice of equal-radius
quantisation hypersurfaces and is not determined by
whether a particular coordinate is timelike or spacelike
in the associated classical metric. In particular, the
change of causal character of the classical coordinates
across a horizon does not, by itself, change the chosen
radial evolution parameter
\cite{Koch:2025yuz}.

\subsubsection{The classical metric functions}

Before giving the quantum properties of the solutions of (\ref{eq:intro_Ehrenfest}), let's summarise the classical solutions, 
which are also described by this equation.
The classical solutions of the Einstein equations correspond to $n(r)=\langle \hat n \rangle$ and $g_{cl}=\langle \hat g \rangle$.
For these, one identifies one integration constant with the  point mass $M_0$ giving the (anti-)de~Sitter–Schwarzschild metric,
\begin{equation}\label{eq_gcln1}
n(r)=1, \qquad
g_{cl}(r)=1-\frac{2 G_N M_0}{c^2 r}-\frac{\Lambda}{3}\,r^2.
\end{equation}
For $\Lambda=0$ this reduces to Schwarzschild; for $\Lambda>0$ (de~Sitter) there are generically two positive roots of $g(r)=0$ (a black–hole and a cosmological horizon), while for $\Lambda<0$ (AdS) there is only the black–hole horizon.
%
Horizons are the positive solutions of $g(r)=0$:
\begin{equation}
1-\frac{2 G_N M_0}{c^2 r}-\frac{\Lambda}{3}\,r^2 = 0.
\end{equation}
When the dimensionless combination $\frac{G_N M_0 \sqrt{\Lambda}}{c^2}\ll 1$ (relevant for astrophysical black holes and small $\Lambda$), the horizons admit simple asymptotic expansions:

\begin{itemize}
\item \textbf{Schwarzschild (black–hole) horizon} ($\Lambda\ge 0$):
\begin{equation}\label{eq_rhExpand}
r_{\rm h} \;=\; \frac{2G_N M_0}{c^2}  \;+\; \frac{8}{3}\,\Lambda\,\left(\frac{G_N M_0}{c^2}\right)^{3} \;+\; \mathcal{O}\left(\Lambda^{2}\left(\frac{G_N M_0}{c^2}\right)^{5}\right).
\end{equation}
For $\Lambda=0$ one recovers $r_{\rm h}=\frac{2 G_N M_0}{c^2}$.

\item \textbf{Cosmological horizon} (de~Sitter, $\Lambda>0$):
\begin{equation}
r_{\rm c} \;=\; \sqrt{\frac{3}{\Lambda}} \;-\; \frac{G_N M_0}{c^2}  \;+\; \mathcal{O}\!\big(\left(\frac{G_N M_0}{c^2}\right)^{2}\sqrt{\Lambda}\big).
\end{equation}
This is a small inward shift from the de~Sitter radius $r_{\rm dS}=\sqrt{3/\Lambda}$ caused by the central mass.
\end{itemize}

These formulas provide accurate leading–order locations of the horizons whenever $\frac{G_N M_0 \sqrt{\Lambda}}{c^2}\ll 1$. They will serve as reference points when discussing quantum corrections to $n(r)$ and $g(r)$ in the following sections.
In some cases it is further instructive to realize that the curve $g(r)$ has a maximum at the radius $r_i$ with the metric value $g_{cl}(r_i)$
\bea\label{eq_ri}
r_i &=&\frac{3^{1/3}\,G_N^{1/3}\,M_0^{1/3}}{c^{2/3}\Lambda^{1/3}}\\
g_{cl}(r_i)&=&1-\left(\frac{9 G_N^2 M_0^2 \Lambda}{c^4} \right)^{1/3},
\eea

\subsubsection{First quantisation results}
\label{Sec_SERquant}

Solving \eqref{eq:intro_Ehrenfest} for monomials in the canonical variables, i.e.\ for positive integer powers $a,b$ in $\hat g^a\hat p^b$, one finds expectation values of the general structure
\begin{align}
\langle \hat g^{a}\hat p^{b}\rangle
=
\sum_{\substack{i,j,k\ge 0\\ i+j+k=a}}
r^{\,b-j+2k}\;
C_{j,b}\;
\left(
\begin{array}{ccc}
    & a&  \\
     i&j&k 
\end{array}\right)
\left(\frac{-\Lambda}{3}\right)^{k}.
\label{eq_EVGeneral}
\end{align}
Each radial integration of a higher power $a$ or $b$ introduces an additional integration constant; we denote these by $C_{j,b}\;([C_{j,b}]=(\mathrm{J\,s})^b\,\mathrm{m}^{j-b})$. They encode the choice of quantum-spacetime wave function $|\Psi\rangle$ through the (in principle measurable) set of averages \eqref{eq_EVGeneral}. Apart from consistency requirements---most notably that the constants must jointly satisfy quantum uncertainty relations---they are largely unconstrained; see \cite{Koch:2025yuz} for a discussion.

Some of the vacuum expectation values calculated directly from (\ref{eq:intro_Ehrenfest})
are
\bea\label{eq_1EV}
\langle 1 \rangle&=& C_{0,0}\\ \label{eq_gEV}
\langle \hat g \rangle&=&C_{0,0}+\frac{C_{1,0}}{r}+C_{0,0}\frac{r^2 (-\Lambda)}{3}\\ \label{eq_pEV}
\langle \hat p \rangle&=& C_{0,1} r\\ \label{eq_gpEV}
\langle 
(\hat g \hat p)_W\rangle &=&
r C_{0,1}+\frac{1}{3}r^3 (-\Lambda) C_{0,1}+C_{1,1}\\ \label{eq_p2EV}
\langle \hat p^2\rangle&=& r^2 C_{0,2}\\ 
\label{eq_g2EV}
\langle \hat g^2\rangle&=& C_{0,0}+\frac{2C_{1,0}}{r}+\frac{C_{2,0}}{r^2}+\frac{2 C_{1,0} r (-\Lambda)}{3}+C_{0,0}\frac{2 r^2 (-\Lambda)}{3}+C_{0,0}\frac{r^4 (-\Lambda)^2}{9}\\
\label{eq_pgpEV}
\langle ( \hat g \hat p^2)_W\rangle&=& r C_{1,2}+r^2 C_{0,2}+ \frac{1}{3}r^4 (-\Lambda) C_{0,2}
\\
\langle (\hat g^2 \hat p^2)_W\rangle&=&
C_{2,2}+ 2 r C_{1,2}+r^2 C_{0,2}+\frac{2}{3}r^3 (-\Lambda) C_{1,2}+\frac{2}{3}r^4(-\Lambda) C_{0,2}+ \frac{1}{9} r^6 (-\Lambda)^2 C_{0,2}
\label{eq_pgpgEV}
\eea
It should further be noted that, within our first implementation of the framework~\cite{Koch:2025yuz}, we did rescale the radial coordinate by the speed of light, $r \rightarrow r/c$, such that it acquires the dimension of time, and subsequently set $c=1$ for simplicity. 
%
The formulation in terms of (\ref{eq:intro_Ehrenfest}) has already proved useful for obtaining
the expectation values of geometric quantities constructed
from different powers of $\hat g$ and $\hat p$
\cite{Koch:2025yuz}. Such quantities are relevant, for
example, to the $q$-desic description of test-particle motion
in quantum spacetime. In this framework, particle
trajectories are influenced by expectation values of
geometric operators rather than by a purely classical
background metric.

\section{Results}\label{sec_3}

In this section we will focus on 
``practical'' results such as finding the spacetime wave functions and . More formal aspects, concerning the well-posedness of a Hilbert space will be provided in the appendix \ref{sec_Formal}.

\subsection{Radial evolution and Schr\"odinger picture}

We begin in the Heisenberg picture with
\begin{equation}
  \hat H_H(r)=\frac{1}{r}\Big[(1-r^2\Lambda)\,\hat p-\hat g\,\hat p\Big],
\end{equation}
which was already found by Davidson and Yellin~\cite{Davidson:2012dt}.
Since $\hat g\hat p$ is not self-adjoint, we pass to the Hermitian dilation generator
\begin{equation}
  \hat D:=\frac12(\hat g\hat p+\hat p\hat g),\qquad [\hat D,\hat p]=i\hbar\,\hat p,
\end{equation}
and rewrite the Hamiltonian as
\begin{equation}
  \hat H_H(r)=\frac{1}{r}\Big[(1-r^2\Lambda)\,\hat p-\hat D\Big]
  \quad. \label{eq:H}
\end{equation}
In the Schrödinger picture the operators $\hat g,\hat p,\hat D$ are time-independent, while the Hamiltonian, which is built of these time-independent operators still can be explicitly time-dependent
$\hat H_S(r)=\hat H(r)$.

The Schrödinger-picture propagator satisfies
\begin{equation}
  i\hbar\,\partial_r U(r,r_i)=\hat H_S(r)\,U(r,r_i),\qquad U(r_i,r_i)= 1,
\end{equation}
with formal solution the radius-ordered exponential
\begin{equation}\label{eq_Utt01}
  U(r,r_i)=\mathcal R\exp\!\left[-\frac{i}{\hbar}\int_{r_i}^{r}dr'\,\hat H_S(r')\right].
\end{equation}
Because $\{\hat p,\hat D\}$ do \emph{not} commute, one cannot exchange the integral and the exponential.
However, the Lie algebra closes:
\begin{equation}
  [\hat D,\hat p]=i\hbar\,\hat p,\qquad [\hat p,\hat p]=[\hat D,\hat D]=0,
\end{equation}
which allows an exact evaluation of (\ref{eq_Utt01}).

We write
\begin{equation}
  \hat H_S(r)=\alpha(r)\,\hat p+\beta(r)\,\hat D,\qquad
  \alpha(r)=\frac{1-r^2\Lambda}{r},\quad \beta(r)=-\frac{1}{r}.
\end{equation}
The Wei--Norman method seeks $U$ as a product of exponentials along the Lie generators:
\begin{equation}
  U(r,r_i)=e^{\tfrac{i}{\hbar}A(r)\hat p}\,e^{\tfrac{i}{\hbar}B(r)\hat D},\qquad
  A(r_i)=B(r_i)=0. \label{eq:UN}
\end{equation}
Different orderings are possible; \eqref{eq:UN} is convenient for the algebra at hand.

Differentiate \eqref{eq:UN} and use
\begin{equation}
  \frac{d}{dr}\Big(e^{iA/\hbar\hat p}e^{iB/\hbar\hat D}\Big)
  =\frac{i}{\hbar}\Big[(A'+B'A)\hat p+B'\hat D\Big]\,e^{iA/\hbar\hat p}e^{iB/\hbar\hat D},
\end{equation}
where we used the adjoint action $e^{-\frac{i}{\hbar}B\hat D}\,\hat p\,e^{\frac{i}{\hbar}B\hat D}
= e^{B}\hat p$. Matching $i\hbar\,\partial_r U=\hat H_S(r)\,U$ gives the ODE system 
\begin{equation}
\,B'(r)=\frac{1}{r},\qquad A'(r)+B'(r)A(r)=-\alpha(r)\, .
  \label{eq:ABeqs}
\end{equation}
Integrating the above differential equations, we get
\begin{equation} \label{eq_sol_A_B}
  B(r,r_i)=ln\!\Big(\frac{r}{r_i}\Big),\qquad
  A(r,r_i)
  =-1+\frac{r_0}{r}+\frac{r^2 \Lambda}{3}-\frac{r_0^3 \Lambda}{3 r}.
\end{equation}
We readily confirm that $A(r_i,r_i)=B(r_i,r_i)=0$.
Therefore, the exact unitary propagator is
\begin{equation}
\
  U(r,r_i)=
  \exp\!\Big[\frac{i}{\hbar}A(r,r_i)\hat p\Big]\;
  \exp\!\Big[\frac{i}{\hbar}B(r,r_i)\hat D\Big].
\end{equation}

In  the ``position space'' representation, $\hat p=-i\hbar\partial_g$ and
$\hat D=-i\hbar\big(g\partial_g+\tfrac12\big)$, so
\begin{align}
  e^{\frac{i}{\hbar}a\hat p}\psi(g)&=\psi(g+a),\\
  e^{\frac{i}{\hbar}b\hat D}\psi(g)&=e^{b/2}\,\psi(e^{b}g).
\end{align}
We note that the operator $\hat p$ generates shifts in $x$, while the dilation generator rescales both $g$ and $\psi$.
Hence, with $B(r)$ and
$A(r)$ given in (\ref{eq_sol_A_B}), we can write
\begin{equation}
\
  \psi(g,r) =e^{B/2}\;
    \psi\!\left(e^{B}(g+A(r)),\,r_i\right).
\end{equation}

\begin{figure}
    \centering
\includegraphics[width=0.6\linewidth]{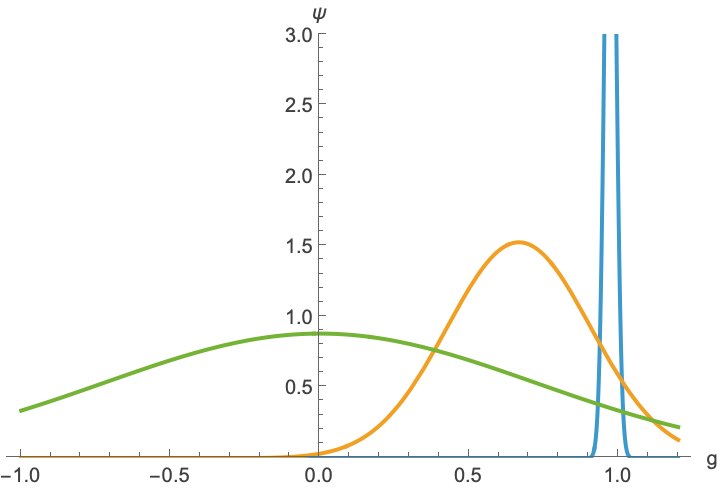}
    \caption{
    Wave functions $\psi_0$ for ($\sigma_i=0.01, \, \Lambda = 10^{-6}, \, G_N=c=M_0=1$, and $r=80$ (blue), $r=6$ (orange), $r=r_h=1$ (green)).
    One can confirm that while evolving $r$ the center stays nicely around the classical value. Further one sees that nothing special happens to these functions at the horizon, even though, strictly speaking, the description may not apply there. 
    However, when one approaches the origin, the green wave-function gets infinitely broad. On the opposite, at large $r$ (orange) the wave function gets very sharp.}
    \label{fig:wtf}
\end{figure}

Let's assume we have a wave function at a given radius $r_0$ to be $\psi(g,r_0)$. Then the radius evolved wave function reads
\be\label{eq_psiofr}
\psi(g,r)=\sqrt{\frac{r}{r_0}}\psi\left( \frac{r}{r_0}\left(-1+\frac{r_0}{r}+g+\frac{r^2 \Lambda}{3}-\frac{r_0^3 \Lambda}{3 r}\right),r_0\right)
\ee
Let's now see how the evolution (\ref{eq_psiofr}) looks like for a given 
shape of a wave function (e.g. a Gaussian), at a given radius.
This is exemplified in figure \ref{fig:wtf}.
An initially sharply localised Gaussian state in the Minkowski regime at large $r$ propagates towards smaller radii, accompanied by an increasing spreading of the wave function, quite similar to the evolution of wave functions $\psi(x,t)$ in non-relativistic quantum mechanics~\cite{Schrodinger:1926iou}.

\subsection{Hermite-Gaussian states}

Harmonic oscillators and the corresponding Gaussian type wave functions have been the most widely used working horses of quantum theories. Let us explore whether, whether these functions can help us to get a deeper understanding of our spacetime quantum states.


For the study of a well-defined class of such wave functions $\psi(g,r_i)$, we should parametrize them conveniently with Gaussian Hermite polynomials:

\be\label{eq_psiHn}
\phi_n(g,r_i)
= \frac{1}{\sqrt{\sigma_i\,2^n n!\,\sqrt{\pi}}}\;
H_n\!\Big(\frac{g-g_i}{\sigma_i}\Big)\;
e^{\Big(-\frac{(g-g_i)^2}{2\sigma_i^2}\Big)},
\qquad n=0,1,2,\dots \;
\ee
where \(H_n\) are the (physicists') Hermite polynomials:
\[
H_n(u)=(-1)^n e^{u^2}\frac{d^n}{du^n}e^{-u^2},\qquad
H_{n+1}(u)=2u\,H_n(u)-2n\,H_{n-1}(u),\quad H_0=1,\;H_1=2u.
\]
The expression (\ref{eq_psiHn}) further contains the initial reference value of the metric variable $g_i$, which is given at an initial radius $r_i$.
We opt to choose the maximum of the classical function $g_{cl}$ in de-Sitter space
\bea\label{eq_ri}
r_i^3&=&\frac{3 G_N M_0}{c^2\Lambda},\\ \nonumber
g_{cl}(r_i)&=&1-\left(\frac{9 G_N^2 M_0^2 \Lambda}{c^4} \right)^{1/3},
\eea
but any other classical choice would do as well. 

\paragraph{Orthonormality and completeness.}
With the \(L^2(\mathbb{R})\) inner product \(\langle f,g\rangle=\int_{-\infty}^{\infty} f^*(g)\,g(g)\,dg\),
\[
\langle \phi_m(\cdot;r_i),\phi_n(\cdot;r_i)\rangle=\delta_{mn},\qquad
\sum_{n=0}^\infty \phi_n(g;r_i)\,\phi_n(\tilde{g} ;r_i)=\delta(g-\tilde{g}).
\]

\paragraph{Parity and first examples.}
\[
\phi_n(g_i + g;r_i)=(-1)^n\phi_n(g_i - g;r_i) ,\qquad
\phi_0(g;r_i)=\frac{e^{-g^2/(2\sigma^2)}}{\pi^{1/4}\sqrt{\sigma}},\quad
\phi_1(g;r_i)=\sqrt{2}\,\frac{g}{\sigma}\,\phi_0(g;r_i).
\]

\paragraph{Use as an expansion basis.}
Any square-integrable, peaked and continuous wave function can be expanded as
\[
\psi(g)=\sum_{n=0}^\infty c_n\,\phi_n(g;r_i),\qquad
c_n=\langle \phi_n(\cdot;r_i),\psi\rangle,
\]
with \(\sigma\) treated as a variational/scale parameter.
Note that $c_n$ can and will in general be complex.

Further interesting properties are ladder operators, scaling relation, self-similar Fourier transform, and states with ``momentum''
\be
\psi_{k,n}(g)=e^{i kg}\phi_n(g)
\ee


We can use the radial evolution relation (\ref{eq_psiofr}) to
evolve an initial wave function (\ref{eq_psiHn}).
The transformation (\ref{eq_psiofr}) involves a linear transformation of the $g$-dependent argument and a $g$-independent scaling of the normalization. Thus, we realize that all $r$-dependence can be accommodated in a shift of $g_i(r_0)\rightarrow g_i(r)$ and in a rescaling of the width $\sigma$, such that at arbitrary radius 
\be\label{eq_psiHnr}
\phi_n(g,r)
= \frac{1}{\sqrt{\sigma(r)\,2^n n!\,\sqrt{\pi}}}\;
H_n\!\Big(\frac{g-g_i(r)}{\sigma(r)}\Big)\;
e^{\Big(-\frac{(g-g_i(r))^2}{2\sigma^2(r)}\Big)},
\qquad n=0,1,2,\dots \;.
\ee
For the initial condition (\ref{eq_ri}), the two $r$-dependent functions are
\bea\label{exxq_sigmar}
\sigma(r)&=& \sigma _i\frac{r_i}{r}\\
g_i(r)&=& 1-\frac{r_i}{r}\left(1-g_i(r_i)-\frac{r_i^2\Lambda}{3}\right)
-\frac{r^2 \Lambda}{3}. \label{eq_gir}
\eea
The relation means that 
given the width at any radius $r_i$ one can calculate the corresponding width at another radius $r$. In particular,
any wave-function in position space becomes infinitely broad, as one approaches the singular region $r\rightarrow 0$.
Further, comparison with (\ref{eq_gcln1}) allows us to identify the classical mass $M$ from the initial condition $g_i(r_i)$ 
\be\label{eq_Mfromgi}
\frac{2 G M}{c^2}= r_i \left(1-g_i(r_i)-\frac{r_i^2\Lambda}{3}\right).
\ee 
A particular example of this relation is obtained if one chooses $\Lambda =0$ and seeks the initial radius $r_i$ for which $g_i(r_i)=0$. 
In this case (\ref{eq_Mfromgi}) immediately gives the leading order Schwarzschild radius (\ref{eq_rhExpand}).

One can relate the initial condition $\sigma_{i,h}$ at Schwarzschild radius $r_h$ to the initial condition $\sigma_{i,m}$ at the maximum of the metric function
by
\be\label{eq_relSigmas}
\sigma_{i,m}=\sigma_{i,h} \frac{r_h}{r_m}.
\ee

For most purposes at noncosmological distances, it will be sufficient to work with $\Lambda=0$. 
In what follows, we will use this limit and we will further choose the initial radius as the Schwarzschild radius $r_i=r_h$, such that $g_i(r_i)=0$.

\begin{figure}[hbt]
\includegraphics[width=0.45\linewidth]{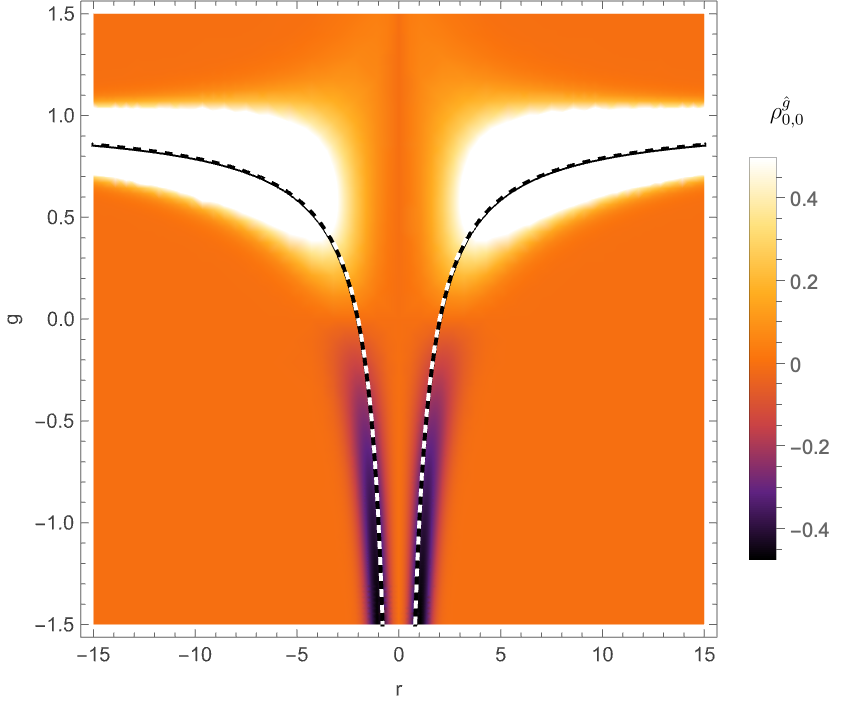}
\includegraphics[width=0.45\linewidth]{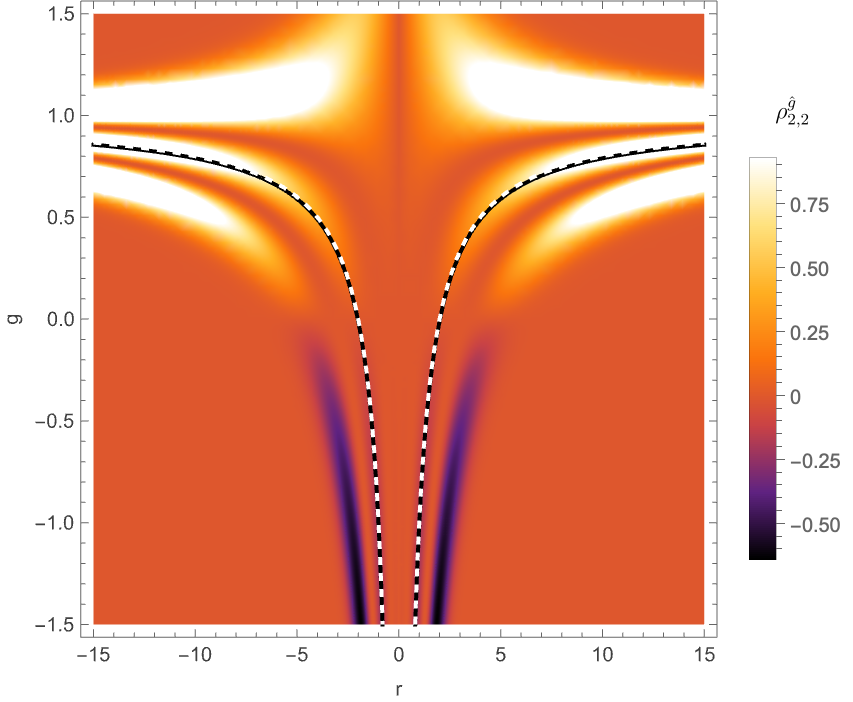}
    \caption{Density plot of $\varrho_{n,n}^{\hat g}(g,r)$ compared to the expectation value $g_i(r)$. The left panel is for $n=0$, while the right panel is for $n=2$. For both plots we used $\Lambda =0, \, \ell_M=G_NM/c^2$ and $\sigma_i=0.8$.}
\label{fig:singlen0}
\end{figure}

The square of the wave functions (\ref{eq_psiHnr}) provide the integrand of the transition matrix element of operators $\hat O$ in the Schr\"odinger picture for a pure $n$ state
\be\label{eq_PropDensDef}
\varrho_{n,n}^{\hat O}(g,r)=\phi^*_n \hat O \phi_n.
\ee
The functions (\ref{eq_psiHnr}) are normalized such that
\be
\int_{-\infty}^{+\infty} dg \; \varrho_{n,n}^{\hat 1}=1,
\ee
which is independent of the state-label $n$.
The same is true for the expectation value of the metric operator of such pure states
\be\label{eq_intrhognn}
\int_{-\infty}^{+\infty} dg \; \varrho_{n,n}^{\hat g}=g_i(r),
\ee
independent of $n$.
This is nicely illustrated in figure
\ref{fig:singlen0}, which has very different probability distributions, but nevertheless lead to the same expectation value.
We see in figure \ref{fig:singlen0}, how the wave function is totally smeared out, when approaching the singularity, while it becomes increasingly sharp for large $r$.

Although, $\langle \hat g\rangle$ is more commonly used for discussions of black hole properties, such as horizon, or mass, it is important to realize that e.g. from a $q$-desic perspective, the time-time component of the metric operator $\hat g_{00}=\hat n^2 \hat g$ is equally important.
Interestingly, we find that also in this case, we can recover the same classical EV
\be
\int_{-\infty}^{+\infty} dg \; \varrho_{n,n}^{\hat n \hat g \hat n}=g_i(r),
\ee
but only if we choose the time-reparametrization energy constant accordingly (for the general formula see \ref{eq_GammaChoice}).
A property, which can be much better understood, by the use of ladder operators.
The corresponding densities,
if plotted, look very similar to (\ref{fig:singlen0}).

\subsection{Ladder operators}

The next, well known incarnation of Gaussian-shaped wave functions is in terms of ladder operators.
We first define a dimensionless position operator $\hat{y}$ and its dimensionless conjugate momentum $\hat{p}_y$:
\begin{equation}
    \hat{y} = \frac{\hat{g} - g_i\hat 1}{\sigma}, \qquad \hat{p}_y = \frac{\sigma \hat{p}_g}{\hbar}
\end{equation}
These operators satisfy the canonical commutation relation $[\hat{y}, \hat{p}_y] = i$.
The annihilation operator $\hat{a}$ and creation operator $\hat{a}^\dagger$ are defined in terms of these dimensionless operators:
\begin{align} \label{eq_operator_a}
    \hat{a} &= \frac{1}{\sqrt{2}}(\hat{y} + i\hat{p}_y) \\ \label{eq_operator_adagger}
    \hat{a}^\dagger &= \frac{1}{\sqrt{2}}(\hat{y} - i\hat{p}_y)
\end{align}
Now we express $\hat g$.
By adding equations (\ref{eq_operator_a}) and (\ref{eq_operator_adagger}), we get $\hat{a} + \hat{a}^\dagger = \frac{2}{\sqrt{2}}\hat{y} = \sqrt{2}\hat{y}$. We can invert this to express $\hat{y}$ in terms of the ladder operators:
\begin{equation}\label{eq_haty}
    \hat{y} = \frac{1}{\sqrt{2}}(\hat{a} + \hat{a}^\dagger)
\end{equation}
Now, we relate this back to our original operator $\hat{g}$. From the definition of $\hat{y}$, we have $\hat{g} = \sigma \hat{y} + g_i(r) \hat{I}$. Substituting equation (\ref{eq_haty}) gives:
\bea \label{eq_gnp_ladder_v2}
    \hat{g} &=& \frac{\sigma}{\sqrt{2}}(\hat{a} + \hat{a}^\dagger) + g_i \hat{I}\\ \label{eq_gnp_ladder_v3}
    \hat p &=& \frac{i \hbar}{\sigma \sqrt{2}}(\hat a^\dagger - \hat a),
\eea
where $\hat{I}$ is the identity operator. 
The basis states $|\phi_m\rangle$ are eigenstates of the number operator $\hat{N} = \hat{a}^\dagger\hat{a}$. The action of the ladder operators on these states is well-known:
\begin{align}
    \hat{a}|\phi_m\rangle &= \sqrt{m} |\phi_{m-1}\rangle \\
    \hat{a}^\dagger|\phi_m\rangle &= \sqrt{m+1} |\phi_{m+1}\rangle.
\end{align}



We now compute the inner product $\langle\phi_n | \hat{g} | \phi_m\rangle$ using our expression for $\hat{g}$ from equation~(\ref{eq_gnp_ladder_v2}).
\begin{equation}
    \langle\phi_n | \hat{g} | \phi_m\rangle = \left\langle\phi_n \left| \left( \frac{\sigma}{\sqrt{2}}(\hat{a} + \hat{a}^\dagger) + g_i \hat{I} \right) \right| \phi_m\right\rangle
\end{equation}
Using the linearity of the inner product, we can split this into three terms:
\begin{equation}
    = \frac{\sigma}{\sqrt{2}}\langle\phi_n|\hat{a}|\phi_m\rangle + \frac{\sigma}{\sqrt{2}}\langle\phi_n|\hat{a}^\dagger|\phi_m\rangle + g_i\langle\phi_n|\hat{I}|\phi_m\rangle
\end{equation}
Let's evaluate each term individually.
 The annihilation term
    \begin{align*}
        \langle\phi_n|\hat{a}|\phi_m\rangle &= \langle\phi_n| \left( \sqrt{m} |\phi_{m-1}\rangle \right) \\
        &= \sqrt{m} \langle\phi_n|\phi_{m-1}\rangle
    \end{align*}
    Since the basis is orthonormal, $\langle\phi_n|\phi_{m-1}\rangle = \delta_{n, m-1}$. So, the term is $\sqrt{m}\,\delta_{n, m-1}$.
     The creation term gives
    \begin{align*}
        \langle\phi_n|\hat{a}^\dagger|\phi_m\rangle &= \langle\phi_n| \left( \sqrt{m+1} |\phi_{m+1}\rangle \right) \\
        &= \sqrt{m+1} \langle\phi_n|\phi_{m+1}\rangle.
    \end{align*}
    Due to orthonormality, this term is $\sqrt{m+1}\,\delta_{n, m+1}$.
    The shift Term gives:
    \begin{align*}
        \langle\phi_n|\hat{I}|\phi_m\rangle &= \langle\phi_n|\phi_m\rangle \\
        &= \delta_{n,m}
    \end{align*}
Combining the three evaluated terms back into equation (9) yields the final expression for the matrix elements:
\begin{equation}\label{eq_gEVMat}
    \langle\phi_n | \hat{g} | \phi_m\rangle = \frac{\sigma}{\sqrt{2}} \left( \sqrt{m} \cdot \delta_{n, m-1} + \sqrt{m+1} \cdot \delta_{n, m+1} \right) + g_i \cdot \delta_{n,m}
\end{equation}
This result shows that the operator $\hat{g}$ has non-zero matrix elements only on the main diagonal ($n=m$) and the first off-diagonals ($n=m\pm1$).
Now, with (\ref{eq_gEVMat}), we can understand why our previous result (\ref{eq_intrhognn}) better: It is the diagonal entries of the matrix (\ref{eq_gEVMat}) that
reproduce the classical metric function.

Next, we expand a
state in this basis, 
\be
\label{eq_psiArbi}
\psi(r,g)=\sum_{n=0}^\infty
c_n \phi_n.
\ee
We can use (\ref{eq_gEVMat}) to calculate the EV
\be\label{eq_ghatEV}
\langle \psi |\hat g|\psi \rangle = g_i(r)
\langle \psi |\psi \rangle + \sigma_i \frac{ \sqrt{2} r_i}{r} \sum_{n=0}^{\infty} \operatorname{Re}(c_n^* c_{n+1}) \sqrt{n+1}.
\ee

We realize that the first term is just the classical metric function, while the 2nd term is a $\propto 1/r$ modification. This means that the latter term shifts the ``mass'', unless $\psi$ contains 
a specific combination of coefficients.

With the same method, we find the matrix for $\hat p_g$:
\begin{equation}
    \langle\phi_n | \hat{p}_g | \phi_m\rangle = \frac{i\hbar}{\sqrt{2}\sigma} \left( \sqrt{m+1} \cdot \delta_{n, m+1} - \sqrt{m} \cdot \delta_{n, m-1} \right).
\end{equation}
If we now calculate the EV for a given wave function $|\psi\rangle$, we find
\be\label{eq_phatEV}
\langle \psi |\hat p|\psi \rangle =
\frac{r}{r_0 \sigma_i}\sum_{n=0}^\infty \sqrt{n+1}\frac{i \hbar}{\sqrt{2}}
(c_{n+1}^* c_n-c_{n+1} c_n^*)
=
\frac{\sqrt{2}\hbar r}{r_0\sigma_i}
\sum_{n=0}^\infty
\sqrt{n+1}\,
\mathrm{Im}\!\left(c_n^*c_{n+1}\right).
\ee

We can see directly that the momentum expectation value vanishes for another special combination of subsequent states.
Now, for further use, we may calculate
\be
    \langle\phi_n | \hat{p}_g^2 | \phi_m\rangle = \frac{-\hbar^2}{2\sigma^2} 
    |c_n^* c_m|
    \left( \sqrt{m+1}\sqrt{m+2}\delta_{n,m+2}-(2m+1)\delta_{n,m}+\sqrt{m}\sqrt{m-1}\delta_{n,m-2}
    \right).
\ee
Next, we calculate the EV for a given wave function $|\psi\rangle$, we find
calculate the EV
\be
\langle \psi |\hat p^2|\psi \rangle =
-\hbar^2
\frac{r^2}{2r_0^2 \sigma_i^2}
\sum_{n=0}^\infty 
\left(2
\sqrt{n+1}\sqrt{n+2}\,\mathrm{Re}(c_n c_{n+2}^*)-(2n+1)
|c_n^* c_{n}|
\right)
\ee

One can use this technique to calculate the expectation value of the $(0,0)$-component of the metric operator $\hat g_{\mu \nu}$ in our framework. The metric operator $\hat g_{00}$ is given by $\hat g_{00} = \hat n^2 \hat g$. Keep in mind that our second class constraint forces us to eliminate the metric function $n$ before going into the quantisation picture by setting $n= c p/(r\Gamma)$ and the quantisation is performed on the constraint surface. Thus the metric function $\hat g_{00}$ becomes $\hat g_{00}= \frac{c^2\hat p^2 \hat g}{r^2 \Gamma^2}$. Using the ladder operators, we can compute the expectation value
\bea
\langle ( \hat p^2 \hat g )_W \rangle &= \sum_{n=0}^{\infty} \left( \frac{\hbar^2 r \left((n+1)\sqrt{n+1}|c_{n}c_{n+1}^*|  -\sqrt{n+3} \sqrt{n+2} \sqrt{n+1}|c_{n+3}c_{n}^*|\right)}{ \sqrt{2} r_i \sigma _i} - \frac{\hbar^2 r^2 g_i(r) \left(  |c_{n}c_{n+2}^*|2\sqrt{n+1} \sqrt{n+2} -(2 n+1) c_n c_n^* \right)}{2 r_i^2 \sigma _i^2} \right).
\eea
Dividing the expression above by $r^2 \Gamma^2/c^2$ results in $\langle \hat g_{00} \rangle$. Repeating these manipulations, we can obtain the EVs of higher power operators.

\subsection{Smartly chosen states and $g$-parity}

When contemplating the potential mass shift (\ref{eq_ghatEV})
we realise that for an arbitrarily chosen $r_i$ and $M_i$, the quantum part, which is proportional to $\sigma_i$ generates a modification of the $1/r$ part, which is classically associated to the mass term. 
Such a mass shift can be avoided by an appropriate choice of basis functions and widths in the expansion of (\ref{eq_psiArbi}).
Given this possibility, we
define a  {\bf{resting}} spacetime state $| \psi_{r}\rangle$ by the conditions:
\begin{itemize}
    \item $\langle \psi |\hat g|\psi \rangle = g_i(r)
\langle \psi |\psi \rangle$
\item $\langle \psi |\hat p|\psi \rangle =0$
\item The above conditions are true for all values of the excitation number $n$
\end{itemize}
To analyze this scenario, let's split the complex coefficients $c_n$ into a real amplitude and a phase
\be\label{eq_cnSplit}
c_n=|c_n| e^{i \phi_n}.
\ee

Inserting this splitting into (\ref{eq_ghatEV}) and (\ref{eq_phatEV}), we deduce a stronger sufficient condition
\be
|c_n| \, |c_{n+1}| \cos (\Delta \phi_{n,n+1})=i|c_n| \, |c_{n+1}| \sin (\Delta \phi_{n,n+1})=0 \quad \forall n \in \mathbb{N},
\ee
where $\Delta \phi_{n,n+1}= \phi_n - \phi_{n+1}$.
Since the cosine and the sine cannot be simultaneously zero, we conclude that  $| \psi_{r}\rangle$ are formed 
by states that have a gap of $\Delta n\ge 2$ for each and every of their modes.
If one imposes more strictly $\Delta n =2$, then one finds
two disconnected subsets of states 
\be\label{eq_psisr}
| \psi_{sr}\rangle =\left \{
\begin{array}{cc}
   | \psi_{sr}^+\rangle  & {\text{with}}\;  c_{2n+1}=0 \; \forall n \in \,  \mathbb{N}_0\\
    | \psi_{sr}^-\rangle  & {\text{with}}\;  c_{2n}=0 \; \forall n \in \,  \mathbb{N}_0.
\end{array}
\right.
\ee
This means that we can define the ``$g$-parity'' operation $\mathbb{P}_g$
as
\be\label{eq_gParity}
\mathbb{P}_g (g-g_i(r)) = - (g-g_i(r)).
\ee
Therefore, the two classes of sr-states have opposite g-parity
\be
\mathbb{P}_g | \psi_{sr}^\pm\rangle= \pm | \psi_{sr}^\pm\rangle,
\ee
in analogy to parity odd and parity even wave functions in quantum mechanics. However, this is a sufficient, although not necessary, condition for a resting spacetime state.\\



\subsection{Selected EVs}\label{sec_selectedEV}

The main observational relevance of our results is that they can be used in the context of $q$-desics. 
For this purpose we listed
in the appendix (\ref{sec_connections})
all required $\langle \hat \Gamma^\mu_{\alpha \beta}\rangle$
that are needed to describe test particle motion in a spherically symmetric QG background.
One realises that the problem reduces to obtaining explicit expressions for the following fundamental operator EVs, which we show for $|\psi_{r}\rangle$ states
\begin{enumerate}
\item $\langle (\hat g )_W \rangle$:
\be
\langle (\hat g )_W \rangle_{r}=g_i(r).
\ee
    \item $\langle ( \hat n^2 \hat g )_W \rangle$:
\bea
\langle (\hat n^2\hat g)_W\rangle_{r} &=& g_i(r)
\frac{c^2 \hbar^2}{2 r_i^2 \Gamma^2 \sigma_i^2}\sum_{n=0}^\infty  \left((1+2 n)|c_n|^2-2\sqrt{n+1}\sqrt{n+2}|c_n c_{n+2}|\right)\\ \nonumber
&&-
\frac{1}{r}
\frac{c^2 \hbar^2 }{2 r_i \Gamma^2 \sigma_i}
\sum_{n=0}^\infty \left(\sqrt{1+n}\sqrt{2+n}\sqrt{3+n}|c_n c_{n+3}| \right).
\eea
We realise that we can adjust the time reparametrisation in terms of the constant 
\be\label{eq_GammaChoice}
\Gamma^2= 
\frac{c^2\hbar^2}{2 r_i^2 \sigma_i^2}\sum_{n=0}^\infty \left((1+2 n)c_n-2\sqrt{n+1}\sqrt{n+2}|c_n c_{n+2}|\right),
\ee
such that
\be\label{eq_gn2EV}
\langle (\hat g \hat n^2)_W\rangle_r=g_i(r)
-\frac{r_i \sigma_i}{r}\frac{\sqrt{2}\sum_{n=0}^\infty \left(\sqrt{1+n}\sqrt{2+n}\sqrt{3+n}|c_n c_{n+3}| \right)}{\sum_{n=0}^\infty \left((1+2 n)|c_n|^2-2\sqrt{n+1}\sqrt{n+2}|c_n c_{n+2}|\right)}.
\ee
Thus, if a state has a gap where  $\Delta n=3$, it implies a shift of the mass term in $\langle (\hat g \hat n^2)_W\rangle$ proportional to the width $\sigma_i$ of the wave function. Instead, if all $\Delta n \neq 3$, like for the $|\psi_{sr}\rangle$ states one has $\langle \hat g \hat n^2\rangle=g_i(r) $. Note that an alternative to the choice (\ref{eq_GammaChoice}) would be a rescaling of the time variable within the $q$-desic equation.

    \item $\langle ( \hat n^2 \hat g^2 )_W \rangle_{sr}$:

\bea
\langle (\hat n^2\hat g^2)_W\rangle_r
&=& g_i(r)^2-g_i(r)
\frac{r_i \sigma_i}{r}\frac{2\sqrt{2}\sum_{n=0}^\infty \left(\sqrt{1+n}\sqrt{2+n}\sqrt{3+n}|c_n c_{n+3}| \right)}{\sum_{n=0}^\infty \left((1+2 n)|c_n|^2-2\sqrt{n+1}\sqrt{n+2}|c_n c_{n+2}|\right)}
\nonumber\\
&&+
\frac{1}{r^2}\,
\frac{c^2\hbar^2}{4\Gamma^2}
\sum_{n=0}^{\infty}
\left[
  (1+2n+2n^2)|c_n|^2
  -2\sqrt{(n+1)(n+2)(n+3)(n+4)}\,|c_n c_{n+4}|
\right].\label{eq_g2n2EV}
\eea
In the $\langle\hat \Gamma^r_{tt}\rangle$  contribution to the $q-$desic equation the EVs (\ref{eq_gn2EV} and \ref{eq_g2n2EV}) are subtracted from each other, thus it is interesting that both expressions share some features. First, they are dominated by the classical EV $g_i(r)$. Second, the mass correction term $\propto 1/r$ has the same structure, differing only by an overall factor of 2. 
Third, the term $\propto 1/r^2$ in (\ref{eq_g2n2EV}), however, has no counterpart in (\ref{eq_gn2EV}). And it also does not vanish if we restrict to a $|\psi_{sr}\rangle$ state.

\item $\left\langle\frac{1}{\hat g}\right\rangle$:

Since this operator is a little bit more subtle, we first need to define the inverse operator as an infinite series around $\hat g\approx \hat 1$, (which is valid in the domain where $\langle \hat g\rangle \neq 0$)
\be\label{eq_ghatInv}
\frac{1}{\hat g}=\frac{\hat I}{\hat I-\hat U}=\sum_{n=0}^\infty  \hat U^{n}
\ee
with $\hat U =(\hat 1-\hat g)$.
Now we recall the definition of $\hat g$ in terms of the ladder operators $\hat a$ and $\hat a^\dagger$ (\ref{eq_gnp_ladder_v2}), which allows us to write
\bea
\hat U &=& -\frac{\sigma}{\sqrt{2}}(\hat{a} + \hat{a}^\dagger) +(1- g_i) \hat{I}\\ \label{eq_Uhat}
&=&
u \,\hat{I}-\sigma \hat y,
\eea
where in the second line we used (\ref{eq_gir}, \ref{eq_gnp_ladder_v2}, and \ref{eq_haty}) and the definition
\bea
u&=&\left( 
\frac{r_i}{r}\left(1-g_i(r_i)-\frac{r_i^2\Lambda}{3}\right)
+\frac{r^2 \Lambda}{3}
\right ).
\eea
Taking higher powers of the  expression (\ref{eq_Uhat}) we get
\be\label{eq_hatUn}
\hat U^n=\sum_{k=0}^{n} \binom{n}{k} u^{n-k} 
(-\sigma \hat y)^k.
\ee
Inserting (\ref{eq_hatUn}) into (\ref{eq_ghatInv}), we get
\be
\frac{1}{\hat g}= \sum_{n=0}^{\infty}\sum_{k=0}^{n} \binom{n}{k} u^{n-k} 
(-\sigma \hat y)^k.
\ee
We can collect from this double sum all terms with the same power of $\sigma \hat y$. Each term is then multiplied by an infinite sum over powers of $u^n$ with $n>k$, which turns out to be
\bea
\frac{1}{\hat g}&=&\frac{1}{1-u}\sum_{k=0}^\infty \left(\frac{-\sigma \hat y}{1-u}\right)^k,\\
&=& \frac{1}{g_i}\left(
1-\frac{\sigma \hat y}{g_i}+\frac{(\sigma \hat y)^2}{g_i^2}+{\mathcal{O}}(\sigma^3)\right)\label{eq_ginvhatSer},
\eea
where we used the classical relation $g_i=1-u$.
Thus, finally we can give the expectation value of this expansion
\bea
\left \langle\frac{1}{\hat g}\right\rangle_{sr}&=& \frac{1}{g_i}\left(
1+\frac{\langle(\sigma \hat y)^2\rangle}{g_i^2}+{\mathcal{O}}(\sigma^3)\right)\label{eq_ginvhatSerEV},
\eea
where we used
\bea
\langle \sigma \hat y \rangle_{r}&=&0\\
\langle (\sigma \hat y)^2 \rangle_{r}&=&
\frac{r_i^2 \sigma_i^2}{2 r^2}\sum_{n_0}^\infty
\left( (1+2n)|c_n|^2+2\sqrt{n+1}\sqrt{n+2}\, \mathrm{Re}(c_n c_{n+2}^*) \right).\label{eq_sig2y2}
\eea
\end{enumerate}

\section{Discussion}\label{sec_4}

Our results naturally raise multiple questions, some of which we will address in this section.

\subsection{Towards spacetime information 
}

The nice looking figures (\ref{fig:singlen0}) seem innocent but they imply a perplexing consequence:\\
Higher modes $n>1$, like the one on the right panel  have more substructure than the lowest mode $n=0$ on the left panel. However, their expectation value, indicated by the dashed line, is identical to the classical function (\ref{eq_gir}), independent of the actual excitation level $n$. The classical function, in turn, is parametrised in terms of an initial radius $r_i$ and an initial value $g_i(r_i)$, which correspond to the classical black hole mass in terms of (\ref{eq_Mfromgi}). Thus, 
\begin{center}
    {\it{``different BH states with different information content 
have the same classical mass parameter $M$.``}} 
\end{center}

This result is surprising because it appears, at first sight, to sit uneasily with some of the most celebrated results of black-hole physics: 
Bekenstein's and Hawking's area-entropy relation
\be\label{eq_SBH}
S_{\rm BH}=\frac{k_{\rm B}c^3 A}{4G_{\rm N}\hbar}.
\ee
According to this law, 
\begin{center}
    {\it{``the classical mass fixes the entropy and therefore the BH information''}}
    \end{center}  
    in terms of the logarithm of the number of compatible microscopic states
\cite{Strominger:1996sh,Hawking:1976de,Hawking:1975vcx,Bardeen:1973gs,Bekenstein:1973ur}.


How could we interpret our result in the light of the standard picture of the black hole mass/entropy relation~(\ref{eq_SBH})?

Three natural possibilities are:
\begin{itemize}
    \item[A)] The specification of Gaussian BH states $n$ contains no physical information.
    \item[B)] 
    Our findings can be interpreted in the spirit of the energy burden effect and almost gapless information storage of black holes
    as it was conjectured by Dvali and collaborators~\cite{Dvali:2020wft,Dvali:2024hsb,Dvali:2025sog,Dvali:2026tia}. 
     \item[C)]
     Our results can be cast into other, known corrections to the entropy law (\ref{eq_SBH})~\cite{Calmet:2021lny,Sen:2012dw,Carlip:2000nv,Kaul:2000kf}.
\end{itemize}

Even though we have not yet investigated the relation (\ref{eq_SBH}) within 
the $q$-desic framework,
we can  make the following comments on the possibilities A)-C): 
\begin{itemize}
\item 
We can exclude option A), since different states $n$ can lead to different test particle motion, which is (at least in principle) information accessible for physical observers.
    \item 
The classical mass $M$ is independent from the state quantum number $n$, which is a possibility outlined in B).
\item
The conserved energy of a $q$-desic test particle, however, has sub-leading corrections which do depend on the quantum state $n$~\cite{Koch:2026jpm}.
Such test particles might eventually fall into the BH (or escape from it) and thus change both the information and the energy in ways that go beyond (\ref{eq_SBH}).
Thus, there is a suppressed but state-dependent relation between energy and information, which could reflect the 
dependency anticipated in B) and possibly also in C).
\item In the conventional Bekenstein–Hawking description (\ref{eq_SBH}), the information content of a black hole is associated with its horizon area, where the classical metric function $g_i(r)$ vanishes.
For the effective metric, the horizon is defined in terms of the expectation value of the inverse metric operator~(\ref{eq_ginvhatSer}). Interestingly, one can see from the $\sigma_i$ expansion (\ref{eq_ginvhatSerEV}) that the QG corrections to this EV become dominant exactly when $g_i\rightarrow 0$.
This hints towards a non-trivial cross correlation between the excitation $n$, the horizon $r_H$, and the information associated to a black hole state.
\end{itemize}
It is intriguing 
to think about the black hole information loss problem~\cite{Hawking:1976ra,Page:1993wv,Almheiri:2012rt,Almheiri:2019qdq} 
from the perspective of our spacetime wave function formulation. 
%
We plan to investigate such fascinating connections and even observational aspects in more detail in our future work.

\subsection{The Schwarzschild black hole: Bald or furry?}
\label{sec:ser-quantum-hair}

In four-dimensional, asymptotically flat vacuum general relativity, a
static black hole with a regular, connected horizon has a Schwarzschild
exterior, uniquely specified by its mass $M$%
~\cite{Israel:1967wq,Chrusciel:2012jk}. Two such black holes of equal
mass therefore predict identical orbits for identically prepared probes.
This uniqueness result concerns the classical exterior geometry.

Several distinct mechanisms have been called quantum hair. Coleman,
Preskill and Wilczek showed how a discrete gauge charge can be detected
outside a black hole through an Aharonov--Bohm effect%
~\cite{Coleman:1991ku}. Hawking, Perry and Strominger proposed soft hair
associated with horizon symmetries~\cite{Hawking:2016msc}. A closer
parallel to SER is the effective-field-theory calculation of Calmet
et al., who found that subleading terms in the exterior gravitational
field can depend on the internal structure of a spherical source, and
studied this dependence during collapse%
~\cite{Calmet:2021stu,Calmet:2023met}.

In the Schwarzschild sector of SER ($\Lambda=0$), Hermite--Gaussian modes
$\phi_j$ with a common centre and width parameter obey (\ref{eq_gir}).
Every mode thus gives the same mass when inferred from the mean field of $\hat g$.
However, the mode dependence also enters the $1/r^2$ term in
$\langle(\hat n^2\hat g^2)_W\rangle$ in Eq.~(\ref{eq_g2n2EV}).
This moment contributes to the radial connection in the $q$-desic
equation~\cite{Koch:2025qzv}. An exterior observer could therefore
probe this state dependence e.g. by comparing orbital periods at the same
areal radius, with time normalised at infinity. 
Thus, many different quantum states of black holes may not only exist but they even
could be distinguished by an idealised observation.
It is in this
operational sense that we can call these black holes ``furry''. 

\subsection{Weyl ordering vs. Normal ordering}

Having expressed the canonical operators in terms of ladder operators, we now investigate normal ordering as an alternative to the Weyl-ordering prescription employed thus far. Although the canonical commutation relation fixes the algebra of the fundamental operators $\hat{g}$ and $\hat{p}$, it does not uniquely determine the quantum representation of composite classical observables. Different ordering prescriptions may therefore lead to different quantum observables associated with the same classical quantity.

In particular, we are interested in whether replacing a previously adopted Weyl-ordered observable by its normal-ordered counterpart is physically justified. By using the commutation relation $[\hat{a},\hat{a}^{\dagger}]=1$, a given product of ladder operators can be expressed as a sum of its normal-ordered part and the contraction terms generated during the rearrangement. For a specified operator expression $\hat{O}$ composed of $\hat{a}$ and $\hat{a}^{\dagger}$, one obtains $\hat O = : \hat O : + \Delta \hat O$
where $:\hat{O}:$ denotes the normal-ordered part of the specified operator expression and $\Delta\hat{O}$ contains all contraction terms generated by the commutation relations. As long as these terms are retained, the rearrangement is an exact algebraic identity and does not modify the original operator. However, normal ordering is also employed as a prescription for defining a quantum observable by discarding the contraction terms. In this case, the physical observable is no longer represented by the original operator $\hat{O}$, but is instead defined as $\hat O_{\mathrm{NO}} \equiv : \hat O : = \hat O - \Delta \hat O$. Such a prescription requires physical justification. In the case of an isolated harmonic oscillator, the contraction contribution to the Hamiltonian is proportional to the identity operator and may be absorbed into a redefinition of the energy reference without modifying energy differences or the unitary dynamics, apart from an overall phase. However, this argument does not generally extend to arbitrary observables, particularly when their absolute values are physically relevant. For higher-order operator products, the contraction terms may contain nontrivial operators rather than merely $c$-number contributions. Consequently, discarding these terms can modify not only the expectation values of the corresponding observable, but also its spectral properties. For example, in the case of the anharmonic oscillator, removing the contraction terms of a quartic interaction modifies the energy differences between states, as demonstrated in Appendix~\ref{sec_app_ordering}. Therefore, defining an observable through normal ordering cannot generally be regarded as a physically irrelevant subtraction and must be justified independently. 

Interestingly, our Weyl-ordered Hamiltonian expressed in ladder operators is already normal ordered, and conversely, normal ordering reproduces the Weyl-ordered Hamiltonian. Thus, both prescriptions yield the same observable in this case. To see this, we use eqs.~(\ref{eq_haty},\ref{eq_gnp_ladder_v2},\ref{eq_gnp_ladder_v3}). Substituting these expressions, the Weyl-ordered Hamiltonian becomes
\begin{equation}
    \hat H_W(r) = \frac{1-r^2\Lambda}{r}\hat p -\frac{1}{2r}(\hat g\hat p+\hat p\hat g)  = \frac{i\hbar(1-r^2\Lambda-g_i (r) )}{r\sigma\sqrt{2}} (\hat a^\dagger-\hat a) -\frac{i\hbar}{2r} (\hat a^{\dagger 2}-\hat a^2) =:\hat H_W:
\end{equation}
The Weyl-ordered product $(\hat{g}\hat{p})_W = \frac{1}{2}(\hat{g}\hat{p}+\hat{p}\hat{g}) = g_i(r)\hat{p}+ \frac{i\hbar}{2} \left(\hat{a}^{\dagger 2}-\hat{a}^{2}\right)$ is already normal ordered when expressed in terms of ladder operators. Alternatively, starting from the unsymmetrized products $\hat{g}\hat{p}$ and $\hat{p}\hat{g}$, one obtains $\hat{g}\hat{p} = (\hat{g}\hat{p})_W+\frac{i\hbar}{2} $ and $\hat{p}\hat{g} = (\hat{g}\hat{p})_W-\frac{i\hbar}{2}$. Applying the normal-ordering prescription directly to their ladder-operator expressions, with the contraction terms omitted, gives
\begin{equation}
    :\hat g\hat p: =:\hat p\hat g: =(\hat g\hat p)_W \quad \Longrightarrow \quad:\hat H_{gp}: =:\hat H_{pg}: =\hat H_W.
\end{equation}

Thus, the Weyl-ordering and normal-ordering prescriptions yield the same Hamiltonian in the present model. However, this equivalence does not generally extend to higher-order geometric observables. A particularly relevant example is the temporal component of the metric, $g_{00}=n^2g$. Using the constraint $n=p/(r\Gamma)$, this component is expressed in terms of the canonical variables as $g_{00}=\frac{p^2g}{r^2\Gamma^2}$.
Within the Weyl-ordering prescription employed thus far, the corresponding quantum observable is defined as
$(\hat{g}_{00})_W:= \frac{1}{r^2\Gamma^2}(\hat{p}^{2}\hat{g})_W $. Having introduced the ladder operators, we may alternatively define the metric observable by applying the normal-ordering prescription directly to the product $\hat{p}^{2}\hat{g}$ and discarding the corresponding contraction terms, namely
$(\hat{g}_{00})_\mathrm{NO} := \frac{1}{r^2\Gamma^2} :\hat{p}^{2}\hat{g}:$. The question is then whether this alternative definition reproduces the previously adopted Weyl-ordered observable or introduces a physically distinct metric operator. Omitting the common prefactor $1/(r^2\Gamma^2)$, the difference between the two prescriptions is found to be
\begin{equation}
    (\hat p^2\hat g)_W \; - : \hat p^2\hat g: = \frac{\hbar^2}{2\sigma^2(r)}\hat g = \frac{\hbar^2}{2 \sigma^2 (r)} \left( g_i (r) \hat 1+ \frac{\sigma(r)}{\sqrt{2}}(\hat a+\hat a^\dagger) \right) \quad \text{where} \quad (\hat p^2\hat g)_W =: \hat p^2\hat g: +\frac{\hbar^2}{2\sigma^2(r)}\hat g.
\end{equation}
The difference cannot generally be interpreted as a mere shift of the reference value of the observable. In particular, the expectation values of the two metric observables differ by $\langle (\hat{g}_{00})_{W}\rangle -\langle(\hat{g}_{00})_{\mathrm{NO}}\rangle=\frac{\hbar^2}{2r^2\Gamma^2\sigma^2(r)}\langle\hat{g}\rangle$. Thus, adopting the normal-ordering prescription instead of Weyl ordering generally modifies the expectation value of the metric component. To further distinguish the effect of discarding contraction terms from that of choosing a particular ordering, we also consider the expression obtained by retaining all contraction terms generated during normal ordering of the unsymmetrized product $\hat{p}^{2}\hat{g}$. Nevertheless, this does not generally coincide with the Weyl-ordered observable employed thus far. Their difference is given by
\begin{equation}
  \left(\hat p^{2}\hat g\right)_W
  - \Big(:\hat p^{2}\hat g: + \Delta (\hat p^{2}\hat g) \Big)
  = \frac{\hbar^{2}}{2\sqrt{2}\,\sigma}
     \Big[\left(\hat a^\dagger+\hat a\right)-\left(3\hat a^\dagger-\hat a\right)\Big]
  = \frac{\hbar^{2}}{2\sqrt{2}\,\sigma}\left(2\hat a-2\hat a^\dagger\right)
  = -\frac{\hbar^{2}}{\sqrt{2}\,\sigma}\left(\hat a^\dagger-\hat a\right)=i\hbar\hat{p}.
\end{equation}
The latter difference can also be obtained directly from the canonical commutation relation, since $(\hat{p}^{2}\hat{g})_W=\hat{p}\hat{g}\hat{p}=\hat{p}^{2}\hat{g}+i\hbar\hat{p}$.
Hence, retaining the contraction terms reconstructs the unsymmetrized product rather than the previously adopted Weyl-ordered observable. Furthermore, the contribution removed by applying the normal-ordering prescription to the unsymmetrized product can be expressed as $\Delta(\hat{p}^{2}\hat{g})=\frac{\hbar^2}{2\sigma^2(r)}\hat{g}-i\hbar\hat{p}$. This explicitly demonstrates that the discarded contraction terms contain nontrivial operators and are not merely $c$-number contributions. These results illustrate two distinct aspects of the ordering ambiguity. On the one hand, adopting different ordering prescriptions for the same classical geometric quantity can lead to inequivalent quantum observables. On the other hand, discarding the contraction terms during normal ordering constitutes an additional prescription that generally modifies the original operator and therefore requires physical justification. In the present example, both the Weyl-ordered and the normal-ordered products are formally Hermitian on a suitable common domain, whereas the unsymmetrized product $\hat{p}^{2}\hat{g}$ is not. However, formal Hermiticity alone does not determine which of the former two prescriptions is physically preferable. Further criteria, such as self-adjointness, the preservation of symmetries, the correspondence with the classical theory, and consistency with the physical interpretation of the metric observables, are required. We therefore do not assume normal ordering to be a physically equivalent replacement for the Weyl-ordering prescription employed in this work. We will leave further investigation of this matter to a future work.


\subsection{Inverse $\hat g$ operators and expectation values}

Even though we assumed that $\hat g / \hat g=\hat I$, it does not automatically follow that the same is true for 
the expectation value of the inverse operator
\be\label{eq_ginvEVrelation}
\left\langle \frac{1}{\hat g}\right \rangle=^?\frac{1}{\langle \hat g\rangle}.
\ee
For this to be true at order $\sigma^2$, we would need according to (\ref{eq_ginvhatSerEV})
\be \label{eq_langd2rang}
\langle (\sigma \hat y)^2 \rangle=0.
\ee
Let's explore this possibility with $|\psi_{sr}\rangle$ states.
Starting from an initial coefficient $b_i$ in the Gaussian expansion of the wave function, an infinite tower of subsequent coefficients is fixed by imposing the condition (\ref{eq_langd2rang}) at any order. 
Interestingly, this kind of induction splits the possible black hole states for which (\ref{eq_langd2rang}) holds into two separate sectors. The sector with even g-parity is given by
\be\label{eq_even}
b_{2k}
=
b_0(-1)^k
\frac{\sqrt{(2k)!}}{2^k k!},
\qquad b_{2k+1}=0.
\ee
The sector with odd g-parity is given by
\be\label{eq_bodd}
b_{2k+1}
=
b_1(-1)^k
\frac{\sqrt{(2k+1)!}}{2^k k!},
\qquad b_{2k}=0.
\ee
However, there is a problem with this:
For large $k$, the coefficients scale like
\be\label{eq_b2klarge}
|b_{2k}|^2
=
|b_0|^2
\frac{(2k)!}{4^k(k!)^2}
=
|b_0|^2\frac{\binom{2k}{k}}{4^k}\propto \frac{1}{\sqrt{k}}.
\ee
That's ``bad'' because it tells us that the sum over (\ref{eq_b2klarge}), which corresponds to the normalisation condition of the wave function, does not converge!
Thus, the equality (\ref{eq_ginvEVrelation})
is excluded for dispersed states supported entirely on one sign of g with finite
moments, by strict convexity or concavity.

However, even though the relation (\ref{eq_ginvEVrelation}) is not true exactly,
it becomes an increasingly precise approximation in the limiting case of $\sigma_i\rightarrow 0$.

\subsection{The operator beach}

\begin{figure}
    \centering
\includegraphics[width=0.52\linewidth]{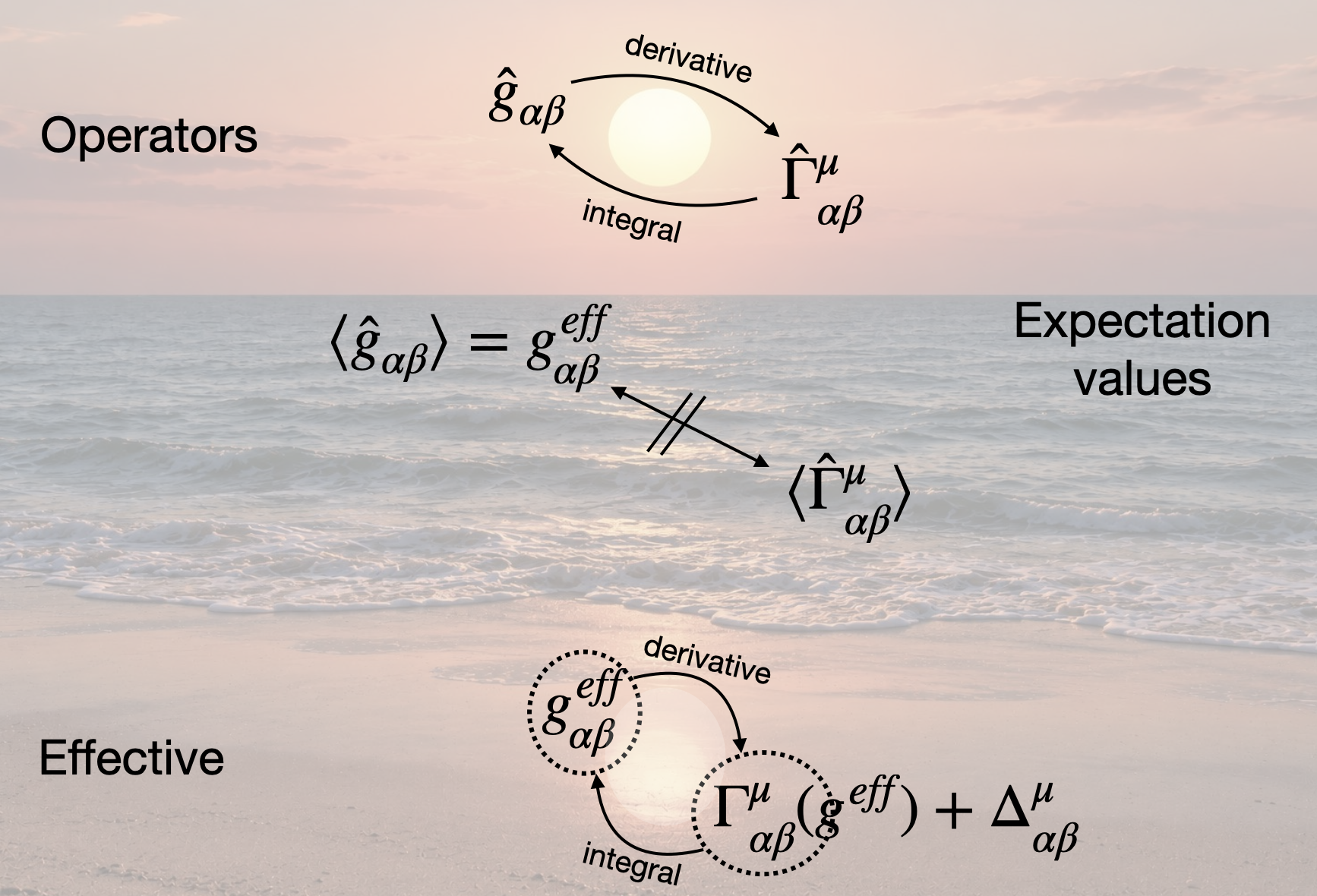}
    \caption{
From a metric operator to a mean
geometry. The difference between the mean connection and the Levi-Civita connection of the
mean metric is denoted by $\Delta^\mu_{\alpha \beta}$.
    }
    \label{fig:OperatorBeach}
\end{figure}

In our above discussion, we encountered metric functions at different levels: operators $\rightarrow$ expectation values $\rightarrow$ effective metric functions. 
Their top to down relation is exemplified in figure \ref{fig:OperatorBeach}, where each of these levels corresponds to one of the states of aggregation we perceive when we contemplate a sunset at the beach (gaseous $\rightarrow$ liquid $\rightarrow$ solid).
For SER, we found the following hierarchical relations
\begin{itemize}
    \item Operator level: Our starting point was the {\it assumption} of metricity at the operator level.  This means that at the operator level, the metric $\hat g_{\alpha \beta}$ and the connection $\hat \Gamma^\mu_{\alpha \beta}$ are mutually related by derivation, or inversely by integration.
    \item Expectation value: Once we take expectation values of the spacetime operators, metricity is in general no longer preserved, e.g. due to the fact that the expectation value of an operator product is not identical to the product of the corresponding expectation values.

    \item Effective plus correction: Interestingly we found in our calculations in the Schr\"odinger picture of SER spacetimes that metricity is recovered as an approximate property for sufficiently sharp wave functions, since 
    both the metric and the connection can be split into an effective metric and an independent non-metricity, which is suppressed by orders of $\sigma$
    \bea
    \langle \hat g_{\alpha \beta}\rangle &=& g^{eff}_{\alpha \beta}\\
    \langle \hat \Gamma^\mu_{\alpha \beta}\rangle&=& \Gamma^\mu_{\alpha \beta}(g^{eff})+ \bar\Delta^\mu_{\alpha \beta}.
    \eea
    \item We further found
    that the effective metric can be expressed as a classical solution of the Einstein equations plus a correction which is again suppressed by higher order of $\sigma$ as shown in equation~(\ref{eq_ginvhatSerEV}). This last splitting of the effective metric $g_{\mu \nu}^{eff}$ is not depicted in figure~\ref{fig:OperatorBeach}.
\end{itemize}

The geometric and dynamical implications of the relations discussed in the second and third points above are further investigated in Ref.~~\cite{Koch:2026jpm}

\clearpage
\section{Summary and Conclusion}\label{sec_5}

We started this paper with the two research questions.
\begin{itemize}
    \item[Q1)] {\it{Is it possible to find a fully self-consistent formulation of SER quantum gravity in the Schr\"odinger picture?}}
    \item[Q2)] {\it{Can the quantum state of a Schwarzschild black hole encode information beyond its mass? If so, 
    how could we extract
    such state-dependent information?}}
\end{itemize}
Now we can provide the following answers:
\begin{itemize}
    \item[A1)] {\it{Yes.\\ In the Schr\"odinger picture, we obtained e.g. the radial evolution of a SER spacetime wave function $\Psi=\Psi(g,r)$ (\ref{eq_psiofr}).}}
    \item[A2)] {\it{Yes, \\a quantum Schwarzschild black hole can encode information beyond its mass. This information can be stored in terms of the 
occupation numbers in the state expansion (\ref{eq_psiArbi}).\\
    We further showed that we can in principle retrieve some of this information by measuring and analysing the motion of test objects through the $q$-desic equations~(\ref{eq_Proptqdesic}).}}
\end{itemize}

Further results, that we obtained on the way are the following.
For the Hermite-Gaussian family of wave functions introduced in Eq.~(\ref{eq_psiHn}), the radial evolution preserves the functional form of the state. Its EV follows the classical Schwarzschild-(anti-)de Sitter metric function, while its width scales according to Eq.~(\ref{exxq_sigmar}). Consequently, the state becomes increasingly sharp at large radii and increasingly broad towards the singular region, while no distinguished behaviour appears at the classical horizon. This evolution is nicely illustrated in figures \ref{fig:wtf} and \ref{fig:singlen0}.

Having a parametrisation of the spacetime wave function in terms of Hermite-Gaussian states allows us to implement ladder operators. In this powerful algebraic language, several interesting properties of
Quantum-gravitational black hole states become transparent: For example, 
classes of states ($|\psi_r\rangle$, \, $|\psi_{sr}\rangle$) for which 
all superpositions of Hermite states contain the same metric expectation value,  Eq.~(\ref{eq_ghatEV}), independent of their excitation numbers.
Hence, the excitation level therefore carries quantum-state information which is not encoded in the classical mass alone.

The distinction between the mean metric and the full quantum geometry becomes especially important for nonlinear observables. The expectation values required for $q$-desic motion retain information about the state even when the mean metric itself is classical. In particular, the inverse metric illustrates explicitly that taking the expectation value and taking the inverse do not commute, as discussed around Eqs.~(\ref{eq_ginvhatSerEV}-\ref{eq_ginvEVrelation}). Exact equality would require non-normalisable states, while the classical relation is recovered increasingly well for sufficiently sharp wave functions.
This leads to a natural hierarchy between operator geometry, expectation-value geometry, and an effective classical description.  The resulting correction to the connection is suppressed for sharply peaked states, so that ordinary metric geometry emerges as an approximate limit.


Some of the main open questions concern the relation between this state information and black-hole entropy, the possible connection with nearly gapless information storage and quantum corrections to the area law, and the observational relevance of the state-dependent corrections entering $q$-desic motion. These issues provide natural directions for extending the present framework.

\begin{acknowledgments}
We thank Á. Rincon and C. Laporte for valuable discussion in the process of preparing this work. We thank G. Dvali for pointing out the relation between our work and his work on quantum memory burden effects. The authors acknowledge the use of ChatGPT for assistance with problem solving, language editing, correcting typographical errors, and improving the clarity of the text. All content was thoroughly reviewed and verified by the authors. The equations and the calculations in this study were solved using Mathematica.

\end{acknowledgments}

{\bf{Conflicts of Interest: }}The authors declare no conflict of interest.\\
{\bf{Data Availability Statement: }}There is no data available for this research.\\


\newpage

\newpage

\appendix


\section{Mathematical foundations}

In this appendix we collect formal and more mathematical aspects of the results presented in the main part.

\label{sec_Formal}
\subsection{Formalism, Hilbert Space and Measure}
Let $\mathcal{H}$ be the Hilbert space of square-integrable wave functions 
$\Psi(g)$ over the configuration variable $g$, with the measure $d\mu(g)$ with a well-defined inner product and norm. We write our Hilbert space as
\begin{equation}
\mathcal{H}_{kin} = L^2(\mathbb{R}, d\mu(g))=L^2(\mathbb{R},C(g) dg) \qquad , \qquad \|\Psi\|^2 = \langle \Psi | \Psi \rangle.
\end{equation}
The Hilbert space $\mathcal{H}_{kin} = L^2(\mathbb{R}, d\mu(g))$ is separable and thus admits 
a countable orthonormal basis $\{\phi_n(g)\}$ satisfying 
\begin{equation}
\langle \phi_m | \phi_n \rangle = \int \phi_m^*(g)\,\phi_n(g)\,d\mu(g) = \delta_{mn},
\qquad 
\sum_n |\phi_n\rangle\langle \phi_n| = \mathbb{I}.
\end{equation}
In constrained Hamiltonian systems, the presence of the constraints does not allow all the states to be physical. Thus we would like to define a physical Hilbert space $\mathcal{H}_{physical}$ where the constraints are satisfied. In our work, we have second class constraints only. Thus, the usual way of defining a physical Hilbert space using constraints is not possible. There, one imposes the condition that the physical Hilbert space is defined by requiring the constraint operators to annihilate the wave functional, $\hat \chi_a | \Psi(g)\rangle = 0$, where $\hat \chi_a $ are first-class constraints being promoted to operator after quantisation. Therefore, the Hilbert space with the presence of the first class constraints is written as $\mathcal{H}_{physical}= \{ \;\; \Psi \in \mathcal{H}_{kin} \quad | \quad \hat \chi_a | \Psi(g)\rangle = 0 \;\; \}$. This does not work when having second class constraints only. When there are second class constraints, one first goes from Poisson brackets to Dirac brackets. The second class constraints then become strongly zero. The quantisation is then performed on the constraint surface. Thus, the Hilbert space is already the physical Hilbert space.

Let the measure be given by $d\mu(g)=C(g)\,dg$, where $C\in C^1(\mathbb{R})$ and $C(g)>0$. The inner product between two quantum states is defined as
\begin{equation}
    \langle \phi,\psi\rangle_C =\int_{\mathbb{R}}d\mu(g)\,\phi^*(g)\psi(g) =\int_{\mathbb{R}}dg\,C(g)\phi^*(g)\psi(g).
\end{equation}

In the following argument, we keep the configuration-space representation of the momentum operator fixed as $\hat{p}=-i\hbar\partial_g$. We also fix the initial domain to be $C_c^\infty(\mathbb{R})$, so that all boundary contributions vanish. Symmetry of the momentum operator requires
\begin{equation}
    \langle\phi,\hat{p}\psi\rangle_C-\langle\hat{p}\phi,\psi\rangle_C=0,
    \qquad
    \forall\,\phi,\psi\in C_c^\infty(\mathbb{R}).
\end{equation}
Using integration by parts, we obtain
\begin{equation}
    \langle\phi,\hat{p}\psi\rangle_C=-i\hbar\int_{\mathbb{R}}dg\,C(g)\phi^*(g)\partial_g\psi(g)=-i\hbar[C(g)\phi^*(g)\psi(g)]_{-\infty}^{+\infty}+i\hbar\int_{\mathbb{R}}dg\, C(g)(\partial_g\phi(g))^*\psi(g)+i\hbar\int_{\mathbb{R}}dg\, C'(g)\phi^*(g)\psi(g).
\end{equation}
On the other hand, we have $\langle\hat{p}\phi,\psi\rangle_C =i\hbar\int_{\mathbb{R}}dg\, C(g)(\partial_g\phi(g))^*\psi(g)$. Consequently,
\begin{equation}
    \langle\phi,\hat{p}\psi\rangle_C -\langle\hat{p}\phi,\psi\rangle_C =-i\hbar[C(g)\phi^*(g)\psi(g)]_{-\infty}^{+\infty} +i\hbar\int_{\mathbb{R}}dg\, C'(g)\phi^*(g)\psi(g).
\end{equation}
Since the test functions have compact support, the boundary term vanishes. Requiring symmetry for all test functions in $C_c^\infty(\mathbb{R})$ therefore implies $C'(g)=0$ throughout the interior of the configuration space. Thus, for the fixed momentum representation and the specified domain, a constant positive weight $C(g)=C_0>0$ is both necessary and sufficient for symmetry. The constant $C_0$ can be absorbed into the normalization of the wave functions, allowing us to choose $C(g)=1$ and hence $d\mu(g)=dg$.
It is important to emphasize that this conclusion is representation-dependent and does not imply the uniqueness of the flat measure among unitarily equivalent representations of the canonical operator algebra. Indeed, for a general positive weight $C(g)$, the momentum operator can instead be represented as $\hat{p}_C=-i\hbar\left(\partial_g+\frac{C'(g)}{2C(g)}\right)$
which is symmetric on the compactly supported test-function domain with respect to the weighted inner product and satisfies the canonical commutation relation $[\hat{g},\hat{p}_C]=i\hbar$ on this domain. The map $V_C:L^2(\mathbb{R},C(g)\,dg)\longrightarrow L^2(\mathbb{R},dg)$ with $(V_C\psi)(g)=\sqrt{C(g)}\,\psi(g)$ is unitary and yields $V_C\hat{p}_C V_C^{-1} =-i\hbar\partial_g$ and $V_C\hat{g}V_C^{-1}=\hat{g}$ with the corresponding operator domains transformed accordingly. Thus, the flat measure is selected here by our choice of the momentum representation rather than by a requirement of uniqueness across all equivalent representations. In the remainder of this work, we adopt the flat-measure representation $\mathcal{H}=L^2(\mathbb{R},dg)$. The symmetry and self-adjointness of the Hamiltonian will be investigated separately in section~\ref{appendix_hamiltonian}.

\subsection{ Metric operator $\hat g $}




We consider the metric operator $\hat{g}$ acting as a multiplication operator in the Hilbert space $\mathcal{H}=L^2(\mathbb{R},dg)$. We define $\hat{g}~:~D~(\hat{g})\rightarrow\mathcal{H}$ with $\hat{g}\psi (g)=g\psi(g),$ for all $\psi\in D(\hat{g})$, where the domain of $\hat{g}$ is given by $D(\hat{g})=\left\{\psi\in\mathcal{H}\mid g\psi\in\mathcal{H}\right\}.$ Equivalently, the domain can be expressed as
\begin{equation}
    D(\hat{g})=\left\{\psi\in L^2(\mathbb{R})\;\middle|\; \int_{\mathbb{R}}dg\,g^2|\psi(g)|^2<\infty\right\}.
\end{equation}
This domain is dense in $\mathcal{H}$, since it contains $C_c^\infty(\mathbb{R})$, which is itself dense in $L^2(\mathbb{R})$.

To establish the symmetry of the metric operator, we consider two arbitrary states $\phi,\psi\in D(\hat{g})$. Since the configuration variable $g$ is real-valued, we obtain
\begin{equation}
    \langle\phi,\hat{g}\psi\rangle=\int_{\mathbb{R}}dg\,\phi^*(g)\,g\psi(g)=\int_{\mathbb{R}}dg\,
      \big(g\phi(g)\big)^*\psi(g)=\langle\hat{g}\phi,\psi\rangle.
\end{equation}
Hence, $\hat{g}$ is symmetric on $D(\hat{g})$, implying $\hat{g}\subseteq\hat{g}^\dagger$.

To establish self-adjointness, we now determine the domain of the adjoint operator $\hat{g}^\dagger$. By definition, for every $\phi\in D(\hat{g}^\dagger)$, there exists an $\eta\in\mathcal{H}$ such that $\langle\phi,\hat{g}\psi\rangle=\langle\eta,\psi\rangle$ for all $\psi\in D(\hat{g})$. Using the explicit action of the metric operator, this condition becomes
\begin{equation}
    \int_{\mathbb{R}}dg\,
    \big(g\phi(g)\big)^*\psi(g)
    =
    \int_{\mathbb{R}}dg\,
    \eta^*(g)\psi(g).
\end{equation}
Since this equality holds, in particular, for all $\psi\in C_c^\infty(\mathbb{R})$, we identify $\eta(g)=g\phi(g) =(\hat{g}^\dagger\phi)(g)$ almost everywhere. The requirement $\eta\in\mathcal{H}$ therefore implies that $g\phi\in\mathcal{H}$. Conversely, every $\phi\in\mathcal{H}$ satisfying $g\phi\in\mathcal{H}$ fulfils the defining condition of the adjoint, with $\eta=g\phi$. Consequently, the domain of the adjoint is given by
\begin{equation}
    D(\hat{g}^\dagger)=\left\{\phi\in\mathcal{H} \mid g\phi\in\mathcal{H} \right\} =D(\hat{g}).
\end{equation}
Since the operator and its adjoint coincide both in their action and in their domains, we conclude
\begin{equation}
    \hat{g}=\hat{g}^\dagger, \qquad D(\hat{g})=D(\hat{g}^\dagger).
\end{equation}
Thus, the metric operator is self-adjoint on its maximal multiplication domain in  $L^2(\mathbb{R},dg)$.

\subsection{Momentum operator $\hat p$}

The situation for the momentum operator requires a more careful analysis of its domain. We initially define the momentum operator on the dense domain $\hat{p}_0 = -i\hbar\partial_g$ with $ D(\hat{p}_0)=C_c^\infty(\mathbb{R})$ in the Hilbert space $\mathcal{H}=L^2(\mathbb{R},dg)$. As shown in the previous subsection, for the choice $C(g)=1$, the momentum operator is symmetric on this domain, i.e. $\hat{p}_0\subseteq\hat{p}_0^\dagger$.

To investigate its self-adjointness, we determine the domain of the adjoint operator. By definition, for every $\phi\in D(\hat{p}_0^\dagger)$, there exists an $\eta\in\mathcal{H}$ such that $\langle\phi,\hat{p}_0\psi\rangle =\langle\eta,\psi\rangle $ for all $\psi\in D(\hat{p}_0)$. Using integration by parts, we obtain
\begin{equation}
    \langle\phi,\hat{p}_0\psi\rangle =-i\hbar\int_{\mathbb{R}}dg \phi^*\partial_g\psi =\int_{\mathbb{R}}dg\,
      (-i\hbar\partial_g\phi)^*\psi,
\end{equation}
where the derivative of $\phi$ is understood in the weak sense. No boundary contribution arises due to the compact support of the test function $\psi$. We identify $\eta=-i\hbar\partial_g\phi=\hat{p}_0^\dagger\phi$. Since both $\phi$ and $\eta$ must belong to $\mathcal{H}$, the domain of the adjoint is given by the Sobolev space $D(\hat{p}_0^\dagger) =H^1(\mathbb{R})=W^{1,2}(\mathbb{R})$ where $H^1(\mathbb{R})=\left\{\phi\in L^2(\mathbb{R})\mid \partial_g\phi\in L^2(\mathbb{R})\right\}$ with the derivative understood in the weak sense. 
An equivalent graph norm of $\hat{p}_0$ is given by $\|\psi\|_{\hat{p}_0}^2=\|\psi\|_{L^2}^2+\frac{\|\hat{p}_0\psi\|_{L^2}^2}{\hbar^2} =\|\psi\|_{L^2}^2 +\|\partial_g\psi\|_{L^2}^2$ which coincides with the $H^1$ Sobolev norm. Since $C_c^\infty(\mathbb{R})$ is dense in $H^1(\mathbb{R})$ with respect to this norm, the closure of $\hat{p}_0$ satisfies $\mathcal{D}(\overline{\hat{p}_0})=H^1(\mathbb{R})=\mathcal{D}(\hat{p}_0^\dagger)$. Since $\hat{p}_0$ is symmetric, we have $\hat{p}_0\subseteq\overline{\hat{p}_0} \subseteq\hat{p}_0^\dagger$. The equality of the domains of the closure and the adjoint therefore implies $\hat{p}_0 \subsetneq \overline{\hat{p}_0} =\hat{p}_0^\dagger$. Thus, the initially defined operator $\hat{p}_0$ is symmetric and essentially self-adjoint, but is not itself self-adjoint on $C_c^\infty(\mathbb{R})$. Its unique self-adjoint extension is given by
\begin{equation}
    \hat{p}:=\overline{\hat{p}_0}
    =\hat{p}_0^\dagger=-i\hbar\partial_g,
    \qquad
    \mathcal{D}(\hat{p})=H^1(\mathbb{R}).
\end{equation}
Here and in the following, the overline denotes the operator closure, whereas the dagger denotes the Hilbert-space adjoint.


For practical calculations involving higher powers and products of the canonical operators $\hat{g}$ and $\hat{p}$, the Schwartz space $\mathcal{S}(\mathbb{R})$ provides a convenient common dense invariant domain. In particular, the Hermite--Gaussian basis functions employed in the present work belong to $\mathcal{S}(\mathbb{R})$. On this domain, the canonical commutation relation $[\hat{g},\hat{p}]=i\hbar$ and polynomial combinations of the canonical operators are well defined.

\subsection{Hamiltonian}\label{appendix_hamiltonian}

Having established the self-adjointness of the canonical 
operators $\hat{g}$ and $\hat{p}$, we now investigate 
the self-adjointness of the Hamiltonian governing the 
radial evolution. The self-adjointness of the individual 
canonical operators does not, in general, imply the 
self-adjointness of their products or linear combinations. 
Therefore, the Hamiltonian requires a separate analysis.

The Weyl-ordered Hamiltonian is given by
\begin{equation}
    \hat{H}_W(r)
    =\frac{1-r^2\Lambda}{r}\hat{p}
    -\frac{1}{2r}
    \left(\hat{g}\hat{p}+\hat{p}\hat{g}\right).
\end{equation}
Throughout the following analysis, we work exclusively 
with the Weyl-ordered Hamiltonian and therefore omit 
the subscript $W$. Using the representations 
$\hat{g}\psi(g)=g\psi(g)$ and 
$\hat{p}\psi(g)=-i\hbar\partial_g\psi(g)$, 
we obtain the differential expression
\begin{equation}
    \hat{H}(r)
    =\frac{i\hbar}{r}
    \left[
        (g-1+r^2\Lambda)\partial_g+\frac{1}{2}
    \right].
\end{equation}
For a fixed radius $r>0$, we introduce the real 
quantity $a(r):=1-r^2\Lambda$, such that the 
Hamiltonian can be written as
\begin{equation}
    \hat{H}_0(r)
    =\frac{i\hbar}{r}
    \left[
        (g-a(r))\partial_g+\frac{1}{2}
    \right].
    \label{eq:H_differential}
\end{equation}
We initially define this operator on the dense domain $D(\hat{H}_0(r))=C_c^\infty(\mathbb{R})$ in the Hilbert space $\mathcal{H}=L^2(\mathbb{R},dg)$. 
The subscript $0$ is introduced to distinguish the 
Hamiltonian $\hat{H}_0(r)$, initially defined on a 
dense test-function domain, from its self-adjoint 
realisation $\hat{H}(r)$, which will subsequently 
be obtained by taking the operator closure.

To establish symmetry, we consider two arbitrary 
states $\phi,\psi\in D(\hat{H}_0(r))$. Integration 
by parts yields
\begin{equation}
    \langle\phi,\hat{H}_0(r)\psi\rangle
    =\frac{i\hbar}{r}
    \int_{\mathbb{R}}dg\,\phi^*
    \left[(g-a)\partial_g\psi+\frac{1}{2}\psi\right]
    =-\frac{i\hbar}{r}
    \int_{\mathbb{R}}dg\,
    \left[(g-a)\partial_g\phi^*
    +\frac{1}{2}\phi^*\right]\psi
    =\langle\hat{H}_0(r)\phi,\psi\rangle
\end{equation}
where the boundary contribution vanishes due to the compact support of the wave functions. Hence,  $\hat{H}_0(r)$ is symmetric on its initial domain, implying $\hat{H}_0(r)\subseteq\hat{H}_0(r)^\dagger$. Symmetry alone, however, is not sufficient to establish self-adjointness, since the domains of the operator 
and its adjoint need not coincide. To investigate essential self-adjointness, we exploit the dilation structure of the Hamiltonian. Our aim is to find a unitary transformation under which the Hamiltonian reduces to a differential operator whose essential self-adjointness has already been established. 

It is important to distinguish between the metric operator $\hat{g}$ and the configuration variable $g$ appearing in its Schr\"odinger representation. The differential expression of the Hamiltonian does not constitute a replacement of the metric operator by a classical quantity, but rather an exact representation of its action on the spacetime wave function. At the operator level, we introduce the shifted metric operator $\hat{x}:=\hat{g}-a(r)\hat I$. Since $a(r)$ is a real scalar at any fixed radius, the canonical commutation relation is preserved, i.e. $[\hat{x},\hat{p}] =[\hat{g}-a(r)\hat I,\hat{p}] =i\hbar \hat I$. The Hamiltonian can therefore be expressed as $\hat{H}_0(r) =-\frac{1}{2r} \left(\hat{x}\hat{p}+\hat{p}\hat{x}\right) =-\frac{1}{r}\hat{D}_x$where $\hat{D}_x$ denotes the dilation generator associated with the shifted metric operator. In the corresponding configuration representation, $\hat{x}$ acts as multiplication by $x=g-a(r)$, while $\hat{p}$ acts as $-i\hbar\partial_x$. The subsequent change of configuration variables is implemented through a unitary transformation of the Hilbert space, under which an arbitrary operator $\hat{O}$ transforms according to $\widetilde{O} =\mathcal{U}_r\hat{O}\mathcal{U}_r^{-1}$ with $ D(\widetilde{O})=\mathcal{U}_rD(\hat{O})$.
Consequently, the quantum operator algebra and its commutation relations are preserved. No classical approximation or replacement of the metric operator by its expectation value is involved in this construction.

Introducing the shifted configuration variable $x=g-a(r)$, Eq.~\eqref{eq:H_differential} becomes
\begin{equation}
    \hat{H}_0(r) =\frac{i\hbar}{r} \left(x\partial_x+\frac{1}{2}\right).
\end{equation}
Since the radius $r$ is fixed throughout this part of the analysis, $a(r)$ is constant with respect to the configuration variable, and hence $\partial_g=\partial_x$. The translation from $g$ to $x$ preserves the integration measure, $dg=dx$, and therefore corresponds to a unitary transformation between the respective $L^2$ representations. The differential operator $x\partial_x$ generates dilations of the configuration variable. In order to transform these dilations into ordinary translations, we seek a new coordinate $y=y(x)$ satisfying
\begin{equation}
    x\partial_x
    =x\frac{dy}{dx}\partial_y
    =\partial_y \qquad \Rightarrow  \qquad \frac{dy}{dx}=\frac{1}{x}
    \qquad \Rightarrow \qquad
    y=\ln|x|
\end{equation}
where the integration constant has been set to zero.
Since the logarithmic transformation is singular at 
$x=0$ and does not distinguish between positive and 
negative values of $x$, we introduce logarithmic 
coordinates separately on the two half-lines, i.e. $x=\pm e^y$ with $y\in\mathbb{R}$. Each half-line is thereby mapped onto an entire copy 
of the real line. The variables $x$ and $y$ introduced 
here are auxiliary configuration variables and should 
not be confused with the position operator or the 
dimensionless operator $\hat{y}$ introduced earlier 
in the main text.

Since the point $x=0$ constitutes a set of measure 
zero, the original Hilbert space can be decomposed 
into the direct sum
\begin{equation}
    L^2(\mathbb{R},dx)
    \simeq
    L^2(\mathbb{R}_{-},dx)
    \oplus
    L^2(\mathbb{R}_{+},dx),
\end{equation}
where $\mathbb{R}_{-}=(-\infty,0)$ and 
$\mathbb{R}_{+}=(0,\infty)$. This decomposition 
allows us to retain the information about the sign 
of $x$ under the logarithmic transformation without 
introducing additional physical degrees of freedom.

However, a change of the configuration variable alone 
is not sufficient to establish unitary equivalence. 
The wave functions must also be transformed in such 
a way that their inner product and norm are preserved. 
Since the absolute Jacobian of the coordinate 
transformation is $\left|\frac{dx}{dy}\right|=e^y,$ the transformed wave functions acquire the factor 
$e^{y/2}$, corresponding to the square root of 
the Jacobian. We therefore introduce the transformation
\begin{equation}
    \mathcal{U}_r:
    L^2(\mathbb{R},dg)
    \longrightarrow
    L^2(\mathbb{R},dy)\oplus L^2(\mathbb{R},dy) \quad \text{defined by}\quad (\mathcal{U}_r\psi)_\pm(y)
    =e^{y/2}\psi(a(r)\pm e^y).
    \label{eq:H_unitary_transformation}
\end{equation}
The two components of the transformed wave function 
correspond to the regions $g>a(r)$ and $g<a(r)$, 
respectively. This transformation preserves the norm, 
since
\begin{equation}
    \|\mathcal{U}_r\psi\|^2
    =\sum_{s=\pm1}
    \int_{\mathbb{R}}dy\,e^y
    |\psi(a(r)+se^y)|^2
    =\int_{-\infty}^{a(r)}dg\,|\psi(g)|^2
    +\int_{a(r)}^{\infty}dg\,|\psi(g)|^2
    =\int_{\mathbb{R}}dg\,|\psi(g)|^2
    =\|\psi\|^2.
\end{equation}

Furthermore, the transformation is invertible almost 
everywhere. For an arbitrary pair of functions 
$\chi_\pm\in L^2(\mathbb{R},dy)$, the corresponding 
wave function in the original representation is 
recovered through
\begin{equation}
    \psi(g)=
    \begin{cases}
        \dfrac{\chi_+(\ln|g-a|)}{\sqrt{|g-a|}},
        & g>a,\\[3mm]
        \dfrac{\chi_-(\ln|g-a|)}{\sqrt{|g-a|}},
        & g<a.
    \end{cases}
\end{equation}
The value at the single point $g=a(r)$ is irrelevant 
in the $L^2$ sense. Consequently, $\mathcal{U}_r$ 
is a surjective linear isometry and therefore a 
unitary transformation. In particular, it preserves 
self-adjointness and essential self-adjointness when 
the corresponding operator domains are transformed 
accordingly.

Consider first the restriction of $\hat{H}_0(r)$ 
to the dense domain $\mathcal{D}_a=C_c^\infty(\mathbb{R}\setminus\{a(r)\})$.
The motivation for considering this restricted domain 
is the singularity of the logarithmic transformation 
at $g=a(r)$. A compactly supported function in the 
original configuration variable does not necessarily 
remain compactly supported under the logarithmic 
transformation if its support contains this point. 
Indeed, approaching $g=a(r)$ corresponds to 
$y\rightarrow-\infty$.

By restricting ourselves initially to smooth functions 
whose compact support does not contain $g=a(r)$, we 
ensure that their transformed counterparts remain 
smooth and compactly supported. The domain 
$\mathcal{D}_a$ is still dense in $\mathcal{H}$, 
since removing a single point does not prevent 
approximation in the $L^2$ norm. This restriction is 
introduced solely as a mathematical step in establishing 
essential self-adjointness and does not impose an 
additional condition on the physical wave functions. Under the transformation $\mathcal{U}_r$, this domain is mapped onto $\mathcal{U}_r\mathcal{D}_a=C_c^\infty(\mathbb{R})\oplus C_c^\infty(\mathbb{R}).$

To determine the action of the Hamiltonian in the 
transformed representation, we differentiate the 
transformed wave function with respect to $y$. 
Using the product and chain rules, we obtain
\begin{equation}
    \partial_y(\mathcal{U}_r\psi)_\pm(y)
    =\partial_y
    \left[e^{y/2}\psi(a(r)\pm e^y)\right]
    =e^{y/2}
    \left[
        \frac{1}{2}\psi(a(r)\pm e^y)
        \pm e^y\psi'(a(r)\pm e^y)
    \right]
    =\left.
        e^{y/2}
        \left[(g-a)\partial_g+\frac{1}{2}\right]
        \psi(g)
      \right|_{g=a(r)\pm e^y}
\end{equation}
where the prime denotes differentiation with respect 
to the original configuration variable $g$. Consequently, on the transformed test-function domain, 
we obtain the operator identity
\begin{equation}
    \mathcal{U}_r
    \left[(g-a)\partial_g+\frac{1}{2}\right]
    \mathcal{U}_r^{-1}
    =
    \partial_y\oplus\partial_y.
\end{equation}
In particular, we observe that the additional term 
$1/2$ originating from Weyl ordering is precisely 
accounted for by the derivative of the Jacobian factor 
$e^{y/2}$. The dilation operator is thereby transformed into an ordinary translation generator.

Introducing the notation $\chi_\pm(y):=(\mathcal{U}_r\psi)_\pm(y)$, we can explicitly express the action of the Hamiltonian in the logarithmic configuration representation as
\begin{equation}
    (\widetilde{H}_{0,\pm}(r)\chi_\pm)(y)
    =\frac{i\hbar}{r}\partial_y\chi_\pm(y).
\end{equation}
Hence, on each of the two branches, the differential expression of the transformed Hamiltonian is given by
\begin{equation}
        \widetilde{H}_{0,\pm}(r)
        =\frac{i\hbar}{r}\partial_y
        =-\frac{1}{r}\hat{p}_{y,0}.
\end{equation}
We observe that the transformed Hamiltonian no longer contains an explicit dependence on the configuration variable $y$. Furthermore, the additional term $1/2$ appearing in the original differential expression has been absorbed through the unitary transformation of the wave function. The Hamiltonian on each branch therefore reduces to a real scalar multiple of the ordinary momentum operator in the logarithmic configuration variable. Combining the two branches, the restriction of the original Hamiltonian to $\mathcal{D}_a$ is unitarily equivalent to
\begin{equation}
    \widetilde{H}_0(r)
    :=\mathcal{U}_r
    \left(
    \left.\hat{H}_0(r)\right|_{\mathcal{D}_a}
    \right)\mathcal{U}_r^{-1}=\frac{i\hbar}{r}\left(\partial_y\oplus\partial_y\right)=-\frac{1}{r}\left(\hat{p}_{y,0}\oplus\hat{p}_{y,0}\right),
\end{equation}
where $\hat{p}_{y,0}=-i\hbar\partial_y$ is the
momentum operator initially defined on
$C_c^\infty(\mathbb{R})$.

The problem of establishing essential self-adjointness of the Hamiltonian has thus been reduced to that of a direct sum of two momentum operators on the real line.
As established in the previous subsection, the momentum 
operator is essentially self-adjoint on 
$C_c^\infty(\mathbb{R})$, with its unique self-adjoint 
extension defined on the Sobolev space
\begin{equation}
    H^1(\mathbb{R})
    =\left\{
        \chi\in L^2(\mathbb{R})
        \;\middle|\;
        \partial_y\chi\in L^2(\mathbb{R})
    \right\},
\end{equation}
where the derivative is understood in the weak sense.

Since multiplication by a nonzero real constant 
preserves essential self-adjointness, and the direct 
sum of two essentially self-adjoint operators is 
essentially self-adjoint on the direct sum of their 
respective domains, $\widetilde{H}_0(r)$ is 
essentially self-adjoint on
$C_c^\infty(\mathbb{R})\oplus C_c^\infty(\mathbb{R})$.
Its unique self-adjoint realisation is given by
\begin{equation}
    \widetilde{H}(r)
    :=\overline{\widetilde{H}_0(r)}
    =-\frac{1}{r}
    \left(\hat{p}_y\oplus\hat{p}_y\right) \quad \text{with the domain} \quad D(\widetilde{H}(r))
    =H^1(\mathbb{R})\oplus H^1(\mathbb{R}).
\end{equation}

Since essential self-adjointness is preserved under 
unitary transformations, the restriction of 
$\hat{H}_0(r)$ to $\mathcal{D}_a$ is essentially 
self-adjoint. Furthermore, since $ \mathcal{D}_a \subset C_c^\infty(\mathbb{R}) \subset \mathcal{S}(\mathbb{R}) $ and the Hamiltonian is symmetric on these domains, 
it is also essentially self-adjoint on 
$C_c^\infty(\mathbb{R})$ and on the Schwartz 
space $\mathcal{S}(\mathbb{R})$. This follows from the fact that an essentially self-adjoint operator possesses a unique self-adjoint extension. Any symmetric extension of such an operator is contained in its self-adjoint closure and therefore has the same closure. Consequently, enlarging the initial domain from $\mathcal{D}_a$ to $C_c^\infty(\mathbb{R})$ or to $\mathcal{S}(\mathbb{R})$ does not alter the resulting self-adjoint realisation of the Hamiltonian.

The essential self-adjointness established above implies
that, for every fixed radius $r>0$, $\hat{H}_0(r) \subsetneq\overline{\hat{H}_0(r)}=\hat{H}_0(r)^\dagger$. Thus, the initially defined symmetric operator $\hat{H}_0(r)$ is not itself self-adjoint on $C_c^\infty(\mathbb{R})$, but its closure is self-adjoint and coincides with its adjoint. The unique self-adjoint realisation of the Hamiltonian is consequently given by
\begin{equation}
    \hat{H}(r) :=\overline{\hat{H}_0(r)}=\hat{H}_0(r)^\dagger=\mathcal{U}_r^{-1}\widetilde{H}(r)\mathcal{U}_r \qquad \text{with} \qquad \mathcal{D}(\hat{H}(r))=\mathcal{U}_r^{-1}\left[H^1(\mathbb{R})\oplus H^1(\mathbb{R})\right].
\end{equation}

The Sobolev-space condition in the transformed 
representation requires both the transformed wave 
functions and their weak derivatives to be 
square-integrable. Since $\mathcal{U}_r$ is unitary, 
square-integrability of the transformed wave functions 
is equivalent to $\psi\in L^2(\mathbb{R})$. To express the derivative condition in the original representation, we may equivalently determine the domain of the adjoint $\hat{H}_0(r)^\dagger$. By definition, for every $\phi\in D(\hat{H}_0(r)^\dagger)$, there exists an $\eta\in\mathcal{H}$ such that $\langle\phi,\hat{H}_0(r)\psi\rangle =\langle\eta,\psi\rangle$ for every $\psi\in C_c^\infty(\mathbb{R})$. Using the differential expression of the Hamiltonian and performing integration by parts in the distributional sense, we identify
\begin{equation}
    \eta=\frac{i\hbar}{r}\left[(g-a(r))\partial_g\phi+\frac{1}{2}\phi\right].
\end{equation}
The requirement $\eta\in\mathcal{H}$ therefore yields $(g-a(r))\partial_g\phi+\frac{1}{2}\phi\in L^2(\mathbb{R})$. Conversely, every $\phi\in L^2(\mathbb{R})$ 
satisfying this condition belongs to the domain of 
the adjoint, since the corresponding $\eta$ fulfils 
its defining relation for all test functions. Since $\phi$ is already required to be 
square-integrable, the additional term $\phi/2$ 
does not impose any further restriction on the 
domain. Using 
$\hat{H}(r)=\hat{H}_0(r)^\dagger$, we consequently obtain $D(\hat{H}(r))=\left\{\psi\in L^2(\mathbb{R})\;\middle|\;(g-a(r))\partial_g\psi\in L^2(\mathbb{R})\right\}$, where the derivative is understood in the distributional sense on $\mathbb{R}$.

In contrast to the momentum operator, whose domain 
requires the weak derivative itself to be 
square-integrable, the Hamiltonian requires only 
a weighted derivative to be square-integrable. 
In particular, no additional boundary or matching 
condition at $g=a(r)$ is required for 
self-adjointness. We thus conclude that the Weyl-ordered SER Hamiltonian admits a unique self-adjoint extension for every fixed radius $r>0$. Moreover, the Schwartz space $\mathcal{S}(\mathbb{R})$ provides a common dense invariant core for the canonical operators and the family of radial Hamiltonians. The latter observation is particularly relevant to the present work, since the Hermite--Gaussian basis functions employed in the main text belong to the Schwartz space. Consequently, these basis functions, as well as their finite linear combinations, belong to the domains of the canonical operators, their polynomial combinations, and the radial Hamiltonian at every positive radius. Although the maximal self-adjoint domain of the Hamiltonian may depend on $r$ through $a(r)$, the Schwartz space provides a radius-independent common domain on which the differential expressions and the corresponding operator algebra are well defined. It is important to distinguish the self-adjointness of the Hamiltonian at a fixed radius from the existence of a unitary radial evolution. Since the Hamiltonian depends explicitly on the evolution parameter $r$, its self-adjointness at each radius does not, by itself, guarantee the existence of a unitary propagator. In particular, the maximal self-adjoint domain of the Hamiltonian may itself depend on the evolution parameter. In the present case, however, the explicit radial evolution operator derived before allows us to establish unitarity directly. This operator acts through an affine transformation of the configuration variable,
\begin{equation}
    [U(r,r_i)\psi](g)
    =\sqrt{\frac{r}{r_i}}\,
    \psi(F_{r,r_i}(g)) \quad \text{where} \quad F_{r,r_i}(g)
    =\frac{r}{r_i}g
    +1-\frac{r}{r_i}
    +\frac{\Lambda}{3r_i}(r^3-r_i^3)
\end{equation}

For positive radii $r,r_i>0$, this affine 
transformation is invertible and maps the entire configuration space $\mathbb{R}$ onto itself. Its Jacobian is given by $\partial_g F_{r,r_i}(g)=\frac{r}{r_i}$. The radius-dependent factor $\sqrt{r/r_i}$ in the propagator corresponds precisely to the square root of this Jacobian, ensuring preservation of the Hilbert-space norm. Indeed, using the substitution $u=F_{r,r_i}(g)$, we obtain
\begin{equation}
    \|U(r,r_i)\psi\|^2
    =\frac{r}{r_i}
    \int_{\mathbb{R}}dg\,
    |\psi(F_{r,r_i}(g))|^2
    =\int_{\mathbb{R}}du\,|\psi(u)|^2
    =\|\psi\|^2.
\end{equation}
Moreover, the affine transformations satisfy $F_{r_i,r_j}\circ F_{r,r_i}=F_{r,r_j},$ such that the corresponding evolution operators obey the composition property $U(r,r_i)U(r_i,r_j)=U(r,r_j).$ Since $F_{r,r}(g)=g$, we also have $U(r,r)=\mathbb{I}.$ Consequently, the propagator is invertible, with $ U(r,r_i)^{-1}=U(r_i,r)=U(r,r_i)^\dagger .$ Thus, $U(r,r_i)$ is unitary on  $L^2(\mathbb{R},dg)$ for every pair of positive radii.

The propagator preserves the Schwartz space, since translations, nonzero dilations, and multiplication by a constant preserve this space. Furthermore, the parameters of the affine transformation and the normalisation factor depend continuously on $r$ and $r_i$ for positive radii. This establishes strong continuity on the Schwartz space and, by its density in $L^2(\mathbb{R},dg)$ together with unitarity, extends to the entire Hilbert space. To verify that the propagator indeed generates the radial evolution governed by the Hamiltonian, we note that its affine argument satisfies $\partial_r F_{r,r_i}(g)=\frac{g-1+r^2\Lambda}{r_i}=\frac{g-a(r)}{r_i}=\frac{g-a(r)}{r}\partial_g F_{r,r_i}(g)$. Furthermore, the radius-dependent normalisation factor satisfies $\partial_r\sqrt{\frac{r}{r_i}}=\frac{1}{2r}\sqrt{\frac{r}{r_i}}.$ Combining these identities and applying the chain rule, we obtain
\begin{equation}
    \partial_r[U(r,r_i)\psi](g)
    =\frac{1}{2r}\sqrt{\frac{r}{r_i}}\,
    \psi(F_{r,r_i}(g))
    +
    \sqrt{\frac{r}{r_i}}\,
    \psi'(F_{r,r_i}(g))
    \partial_r F_{r,r_i}(g)
    =\frac{1}{r}
    \left[
        (g-a(r))\partial_g+\frac{1}{2}
    \right]
    [U(r,r_i)\psi](g).
\end{equation}
Multiplying both sides by $i\hbar$, and using the 
differential expression of the Hamiltonian, yields
\begin{equation}
    i\hbar\partial_r U(r,r_i)\psi =\hat{H}(r)U(r,r_i)\psi
\end{equation}
with $\psi\in\mathcal{S}(\mathbb{R})$. Therefore, the explicit propagator defines a strongly 
continuous unitary radial evolution on 
$\mathcal{H}=L^2(\mathbb{R},dg)$ for all 
$r,r_i>0$, and satisfies the radial Schrödinger 
equation on the common dense invariant core 
$\mathcal{S}(\mathbb{R})$. We have thereby established 
both the essential self-adjointness of the initially 
defined Weyl-ordered SER Hamiltonian and the existence 
of a unitary radial evolution generated by its 
self-adjoint realisation. These results hold for 
positive radii and do not, by themselves, establish 
an extension of the radial evolution through $r=0$.


\subsection{Inverse operators}
\label{app:inverse_operators}

Having established the self-adjointness of the canonical operators and the Hamiltonian, we now investigate the existence and domains of the inverse canonical operators, which are of relevance for the geometric observables entering the q-desic equations.

Let $\hat{A}$ be a self-adjoint operator on a Hilbert space $\mathcal{H}$ with domain $\mathcal{D}(\hat{A})$. If $0\notin\sigma(\hat{A})$, i.e., zero belongs to the resolvent set of $\hat{A}$, the inverse $\hat{A}^{-1}$ exists as a bounded operator defined on the entire Hilbert space. However, the presence of zero in the spectrum does not necessarily preclude the existence of an inverse as an unbounded operator. If $\ker(\hat{A})=\{0\}$, the operator $\hat{A}$ is injective and its inverse can be defined on $\mathcal{D}(\hat{A}^{-1})=\operatorname{Ran}(\hat{A})$, with $\operatorname{Ran}(\hat{A}^{-1})=\mathcal{D}(\hat{A})$. Since $\hat{A}$ is self-adjoint, we have $\operatorname{Ran}(\hat{A})^\perp=\ker(\hat{A}^{\dagger})=\ker(\hat{A})=\{0\}$, implying that $\operatorname{Ran}(\hat{A})$ is dense in $\mathcal{H}$ and hence that $\hat{A}^{-1}$ is densely defined.

Let $\hat{A}=\int_{\mathbb{R}}\lambda\,dE_A(\lambda)$ be the spectral representation of $\hat{A}$, where $E_A$ denotes its projection-valued spectral measure. Since $\ker(\hat{A})=\{0\}$, we have $E_A(\{0\})=0$. The inverse is therefore defined through the spectral functional calculus as
\begin{equation}
    \hat{A}^{-1}
    =\int_{\mathbb{R}\setminus\{0\}}
    \frac{1}{\lambda}\,dE_A(\lambda),
    \qquad
    \mathcal{D}(\hat{A}^{-1})
    =\left\{
        \psi\in\mathcal{H}\ \middle|\
        \int_{\mathbb{R}\setminus\{0\}}
        \frac{1}{\lambda^2}\,d\mu_\psi^A(\lambda)<\infty
    \right\},
    \label{eq:general_inverse_domain}
\end{equation}
where $\mu_\psi^A(B)=\langle\psi,E_A(B)\psi\rangle$ denotes the spectral measure associated with the state $\psi$. Since $f(\lambda)=1/\lambda$ is real-valued away from zero, $\hat{A}^{-1}$ is self-adjoint on its maximal domain. If zero belongs to the continuous spectrum of $\hat{A}$, the inverse is unbounded. The identities $\hat{A}^{-1}\hat{A}\psi=\psi$ and $\hat{A}\hat{A}^{-1}\psi=\psi$ hold for $\psi\in\mathcal{D}(\hat{A})$ and $\psi\in\mathcal{D}(\hat{A}^{-1})$, respectively.

We first apply this construction to the momentum operator $\hat{p}=-i\hbar\partial_g$ with $\mathcal{D}(\hat{p})=H^1(\mathbb{R})$. We introduce the unitary Fourier transformation $\mathcal{F}:L^2(\mathbb{R},dg)\rightarrow L^2(\mathbb{R},dp)$ and its inverse,
\begin{equation}
    \phi(p)=(\mathcal{F}\psi)(p)
    =\frac{1}{\sqrt{2\pi\hbar}}
    \int_{\mathbb{R}}dg\,e^{-igp/\hbar}\psi(g),
    \qquad
    \psi(g)=(\mathcal{F}^{-1}\phi)(g)
    =\frac{1}{\sqrt{2\pi\hbar}}
    \int_{\mathbb{R}}dp\,e^{igp/\hbar}\phi(p).
    \label{eq:inverse_fourier_transform}
\end{equation}
The integral expressions are initially defined on $\mathcal{S}(\mathbb{R})$ and extended to $L^2(\mathbb{R})$ by unitarity. For $\psi\in\mathcal{S}(\mathbb{R})$, integration by parts yields $(\mathcal{F}\hat{p}\psi)(p)=p\phi(p)$, with the boundary contribution vanishing due to the rapid decay of Schwartz functions. Hence, the momentum operator is unitarily equivalent to the multiplication operator $\hat{\tilde{p}}=\mathcal{F}\hat{p}\mathcal{F}^{-1}$, with $(\hat{\tilde{p}}\phi)(p)=p\phi(p)$ and $\mathcal{D}(\hat{\tilde{p}})=\{\phi\in L^2(\mathbb{R},dp)\mid p\phi\in L^2(\mathbb{R},dp)\}$. Since $\sigma(\hat{p})=\sigma(\hat{\tilde{p}})=\mathbb{R}$ and $\ker(\hat{p})=\{0\}$, zero belongs to the continuous spectrum of $\hat{p}$. The inverse momentum operator in momentum space is thus given by
\begin{equation}
    (\hat{\tilde{p}}^{-1}\phi)(p)=\frac{\phi(p)}{p},
    \qquad
    \mathcal{D}(\hat{\tilde{p}}^{-1})
    =\left\{
        \phi\in L^2(\mathbb{R},dp)\ \middle|\
        \int_{\mathbb{R}}dp\,\frac{|\phi(p)|^2}{p^2}<\infty
    \right\}.
    \label{eq:inverse_momentum_domain_fourier}
\end{equation}
Transforming back to the configuration-space representation, we obtain $\hat{p}^{-1}=\mathcal{F}^{-1}\hat{\tilde{p}}^{-1}\mathcal{F}$ with $\mathcal{D}(\hat{p}^{-1})=\{\psi\in\mathcal{H}\mid\mathcal{F}\psi\in\mathcal{D}(\hat{\tilde{p}}^{-1})\}$. By unitary equivalence, $\hat{p}^{-1}$ is a densely defined unbounded self-adjoint operator. For $\psi\in\mathcal{S}(\mathbb{R})$, the inverse-domain condition is equivalent to $\phi(0)=0$, or equivalently $\int_{\mathbb{R}}dg\,\psi(g)=0$. In this case, the inverse momentum operator admits the configuration-space representation $(\hat{p}^{-1}\psi)(g) =\frac{i}{\hbar}\int_{-\infty}^{g}d\tilde{g}\,\psi(\tilde{g})$, since the primitive is square-integrable and satisfies $\hat{p}\hat{p}^{-1}\psi=\psi$. The integration constant is uniquely fixed by square-integrability, since nonzero constant functions do not belong to $L^2(\mathbb{R})$. For general states, the spectral definition and its maximal domain provide the corresponding operator-theoretic formulation.

The inverse metric operator is obtained analogously. Since $\hat{g}$ already acts as a multiplication operator with $\sigma(\hat{g})=\mathbb{R}$ and $\ker(\hat{g})=\{0\}$, its inverse is given by
\begin{equation}
    (\hat{g}^{-1}\psi)(g)=\frac{\psi(g)}{g},
    \qquad
    \mathcal{D}(\hat{g}^{-1})
    =\left\{
        \psi\in\mathcal{H}\ \middle|\
        \int_{\mathbb{R}}dg\,\frac{|\psi(g)|^2}{g^2}<\infty
    \right\}.
    \label{eq:inverse_metric_domain}
\end{equation}
This domain is dense in $\mathcal{H}$, since it contains $C_c^\infty(\mathbb{R}\setminus\{0\})$, which is dense in $L^2(\mathbb{R},dg)$. As a real multiplication operator on its maximal domain, $\hat{g}^{-1}$ is self-adjoint. The same conclusion follows from the adjoint-domain argument employed above for $\hat{g}$, replacing the multiplication function $g$ by $1/g$ and using test functions supported away from zero. The inverse-domain conditions are square-integrability conditions rather than pointwise boundary conditions. In particular, if $|\psi(g)|\sim C|g|^\alpha$ near $g=0$, with $C>0$, local square-integrability of $\psi(g)/g$ requires $\alpha>1/2$. For continuously differentiable, square-integrable functions, membership in $\mathcal{D}(\hat{g}^{-1})$ is therefore equivalent to $\psi(0)=0$, whereas the stronger condition $\psi(g)/g\rightarrow0$ as $g\rightarrow0$ is not necessary. The analogous statements hold for $\phi(p)$ in momentum space.

A distinction must further be made between the domain of an inverse operator and the existence of its expectation value. For a normalised state $\psi$, a finite spectral expectation value of $\hat{A}^{-1}$ exists if and only if $\int_{\mathbb{R}\setminus\{0\}}|\lambda|^{-1}\,d\mu_\psi^A(\lambda)<\infty$, or equivalently $\psi\in\mathcal{D}(|\hat{A}|^{-1/2})$. This condition is weaker than $\psi\in\mathcal{D}(\hat{A}^{-1})$, the latter being equivalent to the finiteness of the second spectral inverse moment $\langle\hat{A}^{-2}\rangle_\psi=\|\hat{A}^{-1}\psi\|^2$. In particular, the inverse canonical expectation values are given by
\begin{equation}
    \langle\hat{g}^{-1}\rangle_\psi
    =\int_{\mathbb{R}}dg\,\frac{|\psi(g)|^2}{g},
    \qquad
    \langle\hat{p}^{-1}\rangle_\psi
    =\int_{\mathbb{R}}dp\,\frac{|\phi(p)|^2}{p},
    \label{eq:inverse_canonical_expectations}
\end{equation}
provided that $\int_{\mathbb{R}}dg\,|\psi(g)|^2/|g|<\infty$ and $\int_{\mathbb{R}}dp\,|\phi(p)|^2/|p|<\infty$, respectively. For states satisfying these integrability conditions but not belonging to the respective inverse-operator domains, the expectation values are understood in the spectral sense rather than as operator inner products. The domains of the inverse operators need not coincide with those of the canonical operators or the radial Hamiltonian. In particular, the Hermite--Gaussian basis functions employed in the main text belong to $\mathcal{S}(\mathbb{R})$, but do not necessarily belong to the inverse-operator domains. For instance, a Hermite--Gaussian state with nonvanishing amplitude at $g=0$ does not possess a finite ordinary spectral inverse metric expectation value. This does not invalidate the state as a solution of the radial Schr\"odinger equation. The inverse-domain conditions are therefore conditions on the applicability of the corresponding observables rather than additional constraints on the physical Hilbert space $\mathcal{H}=L^2(\mathbb{R},dg)$. Finally, we investigate the behaviour of the inverse-operator domains under radial evolution. As established in the previous subsection, the propagator acts through the affine transformation $[U(r,r_i)\psi](g)=\sqrt{s}\,\psi(sg+b)$, where $s=r/r_i>0$ and $b=1-s+\Lambda(r^3-r_i^3)/(3r_i)$. Using the substitution $u=sg+b$, we obtain
\begin{equation}
    \|\hat{g}^{-1}U(r,r_i)\psi\|^2
    =s^2\int_{\mathbb{R}}du\,\frac{|\psi(u)|^2}{(u-b)^2},
    \label{eq:inverse_metric_evolved_domain}
\end{equation}
where the finiteness of the integral determines whether the evolved state belongs to $\mathcal{D}(\hat{g}^{-1})$. Thus, for $b\neq0$, the inverse-domain condition is shifted with respect to the initial configuration variable. In particular, for smooth states, $\psi(0)=0$ does not necessarily imply $[U(r,r_i)\psi](0)=\sqrt{s}\,\psi(b)=0$. Consequently, $\mathcal{D}(\hat{g}^{-1})$ is not in general invariant under radial evolution, i.e. $U(r,r_i)\mathcal{D}(\hat{g}^{-1}) \neq \mathcal{D}(\hat{g}^{-1})$. In contrast, the Fourier representation of the evolved state is given by $(\mathcal{F}U(r,r_i)\psi)(p)=s^{-1/2}e^{ibp/(s\hbar)}\phi(p/s)$. Consequently, for $\psi\in\mathcal{D}(\hat{p}^{-1})$,
\begin{equation}
    \|\hat{p}^{-1}U(r,r_i)\psi\|^2
    =\int_{\mathbb{R}}dp\,\frac{|\phi(p/s)|^2}{sp^2}
    =s^{-2}\|\hat{p}^{-1}\psi\|^2.
    \label{eq:inverse_momentum_evolved_domain}
\end{equation}
Since the propagator is invertible, it follows that $U(r,r_i)\mathcal{D}(\hat{p}^{-1})=\mathcal{D}(\hat{p}^{-1})$ for all positive radii. The inverse momentum domain is therefore invariant under radial evolution, whereas for applications involving inverse metric quantities, the corresponding integrability conditions must be verified throughout the radial interval under consideration.

The above analysis further allows us to characterise the radial regime of applicability of inverse-dependent geometric observables. For states belonging to the common domain $\mathcal{D}(\hat{g})\cap\mathcal{D}(\hat{g}^{-1})$, both the metric operator and its inverse are well defined. In particular, if the spectral support of the evolved state remains separated from $g=0$ throughout a radial interval, the inverse metric expectation value is finite throughout this interval and can be employed in the q-desic equations, provided that the remaining required observables are well defined. The corresponding radial regime can thus be characterised in terms of the spectral properties of the quantum spacetime state.

For the evaluation of inverse metric expectation values in section~\ref{sec_selectedEV} , we are interested in the regime where the metric fluctuations are small compared to the nonvanishing classical reference value $g_i(r)$. We therefore consider states whose spectral support satisfies $|g-g_i(r)|\leq q|g_i(r)|$ with $0<q<1$. Within this sector, the expansion
\begin{equation}
    \hat{g}^{-1}=\frac{1}{g_i(r)}\sum_{k=0}^{\infty}\left(-\frac{\sigma(r)\hat{y}}{g_i(r)}\right)^k
\end{equation}
converges in operator norm to the spectral inverse defined above. Although the Hermite--Gaussian states are not strictly supported within this sector, smoothly localising sufficiently sharply peaked states modifies only their exponentially suppressed tails. For fixed excitation numbers, the resulting corrections to their polynomial moments are smaller than any finite algebraic order in $\sigma(r)/|g_i(r)|$. Hence, the moments of the original Hermite--Gaussian states can be used to calculate the inverse metric expectation values perturbatively. This approximation does not modify the definition of the inverse operator or the underlying physical Hilbert space. Since the dimensionless variable $y=(g-g_i(r))/\sigma(r)$ is preserved under radial evolution, the localisation can be imposed on the initial state, provided that the above spectral condition remains satisfied throughout the radial interval of interest.


\section{Properties of operators and EVs in static spherically symmetric quantum spacetime}

In the main part, we used some mathematical properties about the SER operators and their EVs, which we will state explicitly below.

\subsection{Connections in the $q$-desic equation}
\label{sec_connections}

To solve the $q$-desic equation in static spherically symmetric quantum backgrounds one needs the expectation values of the following connections
\bea
\langle \hat \Gamma^0_{r0}\rangle
&=&\frac{1}{2}\langle \frac{\hat g'}{\hat g}\rangle=\frac{1}{2r}\left( \langle\frac{1}{\hat g}\rangle(1-\Lambda r^2)-1\right), \\
\langle \hat \Gamma^r_{rr}\rangle
&=&-\frac{1}{2}\langle \frac{\hat g'}{\hat g}\rangle=-
\frac{1}{2r}\left( \langle\frac{1}{\hat g}\rangle(1-\Lambda r^2)-1\right), \\
\langle \hat \Gamma^r_{00}\rangle
&=&\frac{1}{2} \langle\hat n^2 \hat g \hat g' \rangle=
\frac{1}{2r} \left( (1- \Lambda r^2) \langle \hat n^2 \hat g\rangle-\langle \hat n^2 \hat g^2\rangle\right),\\
\langle \hat \Gamma^r_{\theta \theta}\rangle &=&- \langle \hat g \rangle r, \\
\langle \hat \Gamma^r_{\phi \phi}\rangle &=&-\langle \hat g \rangle r \sin^2(\theta),\\
\langle \hat \Gamma^\theta_{r\theta}\rangle &=&\langle \hat \Gamma^\phi_{r\phi}\rangle=\frac{1}{r},\\
\langle \hat \Gamma^\theta_{\phi \phi}\rangle &=&- \sin(\theta)\cos(\theta),\\
\langle \hat \Gamma^\phi_{\phi \theta}\rangle &=&\cot (\theta),
\eea


\subsection{Is the expanded inverse an inverse?}

Yes, in the sense of an infinite series we can use (\ref{eq_ginvhatSer}) and (\ref{eq_Uhat}) and thus confirm that
\be\label{eq_ginvg}
\frac{1}{\hat g} \hat g= \hat I.
\ee

\subsection{Use for the $q$-desics}

Within the regime discussed in Appendix~A.5, the expansion (97) provides a systematic hierarchy of corrections in powers of $\sigma/g_i$. For states of definite $g$-parity, only even powers contribute to the expectation value.
\begin{itemize}
    \item Dynamical equations: The connection expectation values $\langle\hat{\Gamma}^{t}_{tr}\rangle$ and $\langle\hat{\Gamma}^{r}_{rr}\rangle$ depend on $\langle\hat{g}^{-1}\rangle$.
    \item Proper time definitions:
    Let's define the proper time as it is used in the formulation of the $q$-desics
    \be
    c^2d\tilde \tau^2= \langle \hat n^2 \hat g\rangle c^2dt^2-\langle \frac{1}{\hat g}\rangle dr^2 - r^2 d\Omega^2
    \ee
    and the proper time as it is classically approximated
    \be
    c^2d \tau^2= \langle \hat n^2 \hat g\rangle c^2dt^2- \frac{1}{\langle\hat g\rangle} dr^2 - r^2 d\Omega^2
    \ee
    The leading order difference between both notions of proper time is
    \be
    \Delta d\tau^2=d\tilde\tau^2- d\tau^2= \left(- \frac{\langle (\sigma \hat y)^2\rangle}{g_i^3}+{\mathcal{O}}(\sigma_i^4)\right)\frac{dr^2}{c^2}.
    \ee
\end{itemize}

\section{Ordering of operators (Normal ordering vs. Weyl ordering)}
\label{sec_app_ordering}

Normal ordering rearranges products of bosonic ladder operators such that all creation operators $\hat a^\dagger$ appear to the left of annihilation operators $\hat a$. Using the canonical commutation relation $[\hat a,\hat a^\dagger]=1$, this rearrangement generally produces additional terms, referred to as contraction terms. For products containing at most two ladder operators, these contributions are either zero or c-numbers, whereas higher-order products can also generate operator-valued corrections. For example,
\begin{equation}
    \hat a\hat a^\dagger
    =:\hat a\hat a^\dagger:+1
    =\hat a^\dagger\hat a+1,
\end{equation}
\begin{equation}
    \hat a^2\hat a^\dagger
    =:\hat a^2\hat a^\dagger:+2\hat a
    =\hat a^\dagger\hat a^2+2\hat a,
\end{equation}
and
\begin{equation}
    \hat a\hat a^\dagger\hat a\hat a^\dagger
    =(\hat a^\dagger)^2\hat a^2
    +3\hat a^\dagger\hat a+1.
\end{equation}
Thus, contractions of higher-order products may contain lower-order operators in addition to c-number contributions.

More generally, for an arbitrary product of bosonic ladder operators $A_i\in\{\hat a,\hat a^\dagger\}$, Wick's theorem provides a systematic expansion in terms of normal-ordered products:
\begin{equation}
    A_1A_2\cdots A_N
    =\sum_P
    \left(\prod_{(i,j)\in P}C_{ij}\right)
    :\prod_{k\notin V(P)}A_k:,
\end{equation}
where $P$ runs over all possible sets of disjoint pairs $(i,j)$ with $i<j$, including the empty set, and $V(P)$ denotes the indices belonging to these pairs. The uncontracted operators retain their original relative order inside the normal-ordering symbol. For bosonic ladder operators, the contractions are defined by
\begin{equation}
    C_{ij}=\langle0|A_iA_j|0\rangle
    =
    \begin{cases}
        1, & A_i=\hat a,\quad A_j=\hat a^\dagger,\\
        0, & \text{otherwise},
    \end{cases}
    \qquad i<j.
\end{equation}
In particular, for a product containing $m$ annihilation operators followed by $n$ creation operators, Wick's theorem reduces to
\begin{equation}
    \hat a^m(\hat a^\dagger)^n
    =
    \sum_{k=0}^{\min(m,n)}
    k!\binom{m}{k}\binom{n}{k}
    (\hat a^\dagger)^{n-k}\hat a^{m-k}.
\end{equation}
Here, the coefficient counts the possible contractions between $k$ annihilation and $k$ creation operators.

It is important to distinguish between rewriting an operator in normal-ordered form and defining an observable by discarding the contraction terms. In the former case, the identity
\begin{equation}
    \hat O=:\hat O:+\Delta\hat O
\end{equation}
preserves the original operator exactly. In the latter case, the contraction terms $\Delta\hat O$ are omitted, producing a generally different operator. Moreover, this prescription must be specified with respect to a particular operator expression, since an algebraically equivalent expression may already be normal ordered. Whether the omitted terms are physically irrelevant depends on the observable and the system under consideration. This distinction can be illustrated using the harmonic and anharmonic oscillators.\\
\newline
Consider the harmonic oscillator Hamiltonian in its symmetrized form,
\begin{equation}
    \hat H_0
    =\frac{\hbar\omega}{2}
    \left(\hat a\hat a^\dagger
    +\hat a^\dagger\hat a\right)
    =\hbar\omega
    \left(\hat a^\dagger\hat a+\frac12\right).
\end{equation}
Applying the normal-ordering prescription to the symmetrized expression and discarding the contraction gives
\begin{equation}
    \hat H_{0,\mathrm{NO}}
    =\hbar\omega\hat a^\dagger\hat a
    =\hat H_0-\frac{\hbar\omega}{2}\hat{\mathbb I}.
\end{equation}
The difference is a c-number proportional to the identity, corresponding to the zero-point energy. For an isolated oscillator, this term shifts all energy eigenvalues equally and therefore leaves the energy differences unchanged:
\begin{equation}
    E_n-E_m=\hbar\omega(n-m).
\end{equation}
Consequently, removing the zero-point contribution does not affect the relative phases, transition frequencies, or dynamics of the isolated oscillator, apart from an overall phase in the quantum state. This removal is a choice of energy reference rather than a necessary consequence of algebraic normal ordering, since the expression $\hbar\omega(\hat a^\dagger\hat a+1/2)$ is itself already normal ordered.\\
\newline
The situation differs when higher-order interactions are present. Consider a quartic perturbation of the harmonic oscillator,
\begin{equation}
    \hat H=\hat H_0+\lambda\hat x^4,
    \qquad
    \hat x=x_0(\hat a+\hat a^\dagger),
    \qquad
    x_0=\sqrt{\frac{\hbar}{2m\omega}}.
\end{equation}
Applying Wick's theorem gives
\begin{equation}
    (\hat a+\hat a^\dagger)^4
    =:(\hat a+\hat a^\dagger)^4:
    +6:(\hat a+\hat a^\dagger)^2:
    +3.
\end{equation}
Therefore, the Hamiltonian can be written exactly as
\begin{equation}
    \hat H
    =\hat H_0+\lambda x_0^4
    \left[
    :(\hat a+\hat a^\dagger)^4:
    +6:(\hat a+\hat a^\dagger)^2:
    +3
    \right].
\end{equation}
Unlike the harmonic case, the contraction terms contain both a c-number and an operator-valued contribution. While the constant term $3\lambda x_0^4$ produces a uniform energy shift, the quadratic contribution $6\lambda x_0^4:(\hat a+\hat a^\dagger)^2:$ modifies the Hamiltonian nontrivially. Consequently, discarding all contraction terms changes the energy spectrum rather than merely shifting its reference. This can be demonstrated explicitly using first-order perturbation theory. For the original quartic perturbation, the energy correction to the harmonic oscillator eigenstate $|n\rangle$ is
\begin{equation}
\begin{aligned}
    E_n^{(1)}=\lambda\langle n|\hat x^4|n\rangle=3\lambda x_0^4(2n^2+2n+1).
\end{aligned}
\end{equation}
In contrast, if the contraction terms are discarded and only the fully normal-ordered quartic interaction is retained, the perturbation becomes $\hat V_{\mathrm{NO}}=\lambda x_0^4:(\hat a+\hat a^\dagger)^4: $ leading to
\begin{equation}
    E_{n,\mathrm{NO}}^{(1)}=\langle n|\hat V_{\mathrm{NO}}|n\rangle=6\lambda x_0^4n(n-1).
\end{equation}
The difference between the two corrections is
\begin{equation}
    E_n^{(1)}-E_{n,\mathrm{NO}}^{(1)}
    =\lambda x_0^4(12n+3),
\end{equation}
which depends explicitly on the quantum number $n$. Thus, the discrepancy cannot be absorbed into a constant redefinition of the energy reference. In particular, the first-order correction to the energy gap between the ground and first excited states is
\begin{equation}
    E_1^{(1)}-E_0^{(1)}
    =12\lambda x_0^4
    \qquad \quad
    E_{1,\mathrm{NO}}^{(1)}
    -E_{0,\mathrm{NO}}^{(1)}
    =0.
\end{equation}
Hence, discarding the contraction terms changes physically relevant energy differences, demonstrating that the resulting Hamiltonians describe different quantum systems. These examples illustrate that the algebraic rearrangement of operators into normal-ordered form does not itself change an observable, provided all contraction terms are retained. However, discarding these terms is an additional prescription whose physical validity must be established separately. For an isolated harmonic oscillator, the discarded contribution can be interpreted as an irrelevant constant energy shift, whereas for higher-order interactions, operator-valued contractions can modify the spectrum and dynamics. The same consideration applies to observables other than the Hamiltonian. In particular, higher-order products of the metric and momentum operators may produce nontrivial contraction terms, as illustrated by the operator $\hat p^2\hat g$ in the main discussion. Such contributions cannot generally be interpreted as vacuum-energy offsets, and their removal may change the corresponding observable. Therefore, normal ordering should not be regarded as a universally equivalent alternative to Weyl ordering; the appropriate ordering prescription must be justified by the mathematical structure and physical requirements of the observable under consideration.

We now apply the preceding considerations to the product $\hat{p}^{2}\hat{g}$, which enters the quantisation of the temporal metric component $g_{00}=n^2g$. Our objective is to compare the previously adopted Weyl-ordered observable $(\hat{p}^{2}\hat{g})_W$ with the alternative observable $:\hat{p}^{2}\hat{g}:$ defined through the normal-ordering prescription. In addition, we retain the contraction terms generated during normal ordering of the unsymmetrized product in order to distinguish the consequences of discarding these terms from those of choosing a particular operator ordering. To this end, we first express the unsymmetrized product $\hat{p}^{2}\hat{g}$ in terms of ladder operators:
\begin{align}\label{eq_p2g_noOrdering}
\hat p^2\hat g = -\frac{\hbar^2}{2\sigma^2(r)}
\Bigg\{ g_i(r) \left( \hat a^{\dagger 2} -\hat a^\dagger\hat a -\hat a\hat a^\dagger +\hat a^2 \right)
 +\frac{\sigma(r)}{\sqrt{2}} \left( \hat a^{\dagger 2}\hat a+\hat a^{\dagger 3}-\hat a^\dagger\hat a^2-\hat a^\dagger\hat a\hat a^\dagger  -\hat a\hat a^\dagger\hat a -\hat a\hat a^{\dagger 2} +\hat a^3 +\hat a^2\hat a^\dagger \right) \Bigg\}
\end{align}

\begin{align}\label{eq_p2g_NormalOrderingPlusContractionTerms}
    \hat p^2\hat g  &= \underbrace{: \hat p^2\hat g :}_{\text{Normal-ordered part}} + \underbrace{ \Delta ( \hat p^2\hat g )}_{\text{Contraction term}}  \\ \nonumber & =\underbrace{ \frac{\hbar^2}{2\sigma^2(r)} \Bigg\{ g_i(r)\left(2\hat a^\dagger\hat a-\hat a^{\dagger 2}-\hat a^2\right)+\frac{\sigma(r)}{\sqrt{2}}\left(-\hat a^{\dagger 3}+\hat a^{\dagger 2}\hat a+\hat a^\dagger\hat a^2-\hat a^3\right)\Bigg\}}_{\text{Normal-ordered part}}+\underbrace{\frac{\hbar^2}{2\sigma^2(r)} \Bigg\{ g_i(r)\hat I+\frac{\sigma(r)}{\sqrt{2}}(3\hat a^\dagger-\hat a)\Bigg\}  }_{\text{Contraction terms}}
\end{align}

\begin{align}\label{eq_p2g_WeylOrdering}
    (\hat p^2\hat g)_W & = \frac{1}{3}\left( \hat p^2\hat g+\hat p\hat g\hat p+\hat g\hat p^2 \right) = \frac{\hbar^2}{2\sigma^2(r)} \Bigg[ g_i(r) \left( 2\hat a^\dagger\hat a+\hat I -\hat a^{\dagger 2} -\hat a^2 \right) +\frac{\sigma(r)}{\sqrt{2}} \left( -\hat a^{\dagger 3} +\hat a^{\dagger 2}\hat a +\hat a^\dagger\hat a^2 -\hat a^3 +\hat a^\dagger+\hat a \right) \Bigg] 
\end{align}

Eq.~\ref{eq_p2g_noOrdering} expresses the unsymmetrized product $\hat{p}^{2}\hat{g}$ in terms of ladder operators. The decomposition of Eq.~\ref{eq_p2g_NormalOrderingPlusContractionTerms} into a normal-ordered part and contraction terms is an exact algebraic identity. The normal-ordered part alone, $:\hat{p}^{2}\hat{g}:$, defines the alternative observable when the contraction terms are discarded. In contrast, the Weyl-ordered expression in Eq.~\ref{eq_p2g_WeylOrdering} represents the ordering prescription previously employed for the corresponding geometric observable. Although retaining all contraction terms reconstructs the unsymmetrized product exactly, it does not generally reproduce the Weyl-ordered observable. In the following, we evaluate the expectation values of these expressions in a general quantum state $|\Psi\rangle$ in order to examine the consequences of the different ordering choices and of retaining or discarding the contraction terms.

\begin{align}\label{eq_VEVp2g_NormalOrderingPlusContractionTerms}
\langle\Psi| \hat p^2\hat g |\Psi\rangle & = \langle\Psi| :\hat p^2\hat g :+ \Delta ( \hat p^2\hat g) |\Psi\rangle = \langle\Psi| :\hat p^2\hat g: |\Psi\rangle + \langle\Psi| \Delta ( \hat p^2\hat g) |\Psi\rangle
\\ \nonumber &=\frac{\hbar^2}{2\sigma^2(r)}
\Bigg\{
g_i(r)
\Bigg[
2\sum_{n=0}^{\infty}n\,c_n^*c_n
-
\sum_{n=0}^{\infty}
\sqrt{(n+1)(n+2)}
\left(
c_n^*c_{n+2}
+c_{n+2}^*c_n
\right)
\Bigg]
+\frac{\sigma(r)}{\sqrt{2}}
\Bigg[
\sum_{n=0}^{\infty}
n\sqrt{n+1}
\left(
c_n^*c_{n+1}
+c_{n+1}^*c_n
\right)
\\ \nonumber & -
\sum_{n=0}^{\infty}
\sqrt{(n+1)(n+2)(n+3)}
\left(
c_n^*c_{n+3}
+c_{n+3}^*c_n
\right)
\Bigg]\Bigg\} + \underbrace{ \frac{\hbar^2}{2\sigma^2(r)} \Bigg\{
\begin{aligned}
g_i(r)
\sum_{n=0}^{\infty}c_n^*c_n+\frac{\sigma(r)}{\sqrt{2}}
\sum_{n=0}^{\infty}
\sqrt{n+1}
\left(
3c_{n+1}^*c_n
-c_n^*c_{n+1}
\right)
\end{aligned}
\Bigg\} }_{\text{Contraction contribution}}
\end{align}

\begin{align}\label{eq_VEVp2g_WeylOrdering}
\langle\Psi|(\hat p^2\hat g)_W|\Psi\rangle
& =\frac{\hbar^2}{2\sigma^2(r)}
\Bigg\{
g_i(r)
\Bigg[
2\sum_{n=0}^{\infty}n\,c_n^*c_n-
\sum_{n=0}^{\infty}
\sqrt{(n+1)(n+2)}
\left(
c_n^*c_{n+2}
+c_{n+2}^*c_n
\right)
\Bigg]
+\frac{\sigma(r)}{\sqrt{2}}
\Bigg[
\sum_{n=0}^{\infty}
n\sqrt{n+1}
\left(
c_n^*c_{n+1}
+c_{n+1}^*c_n
\right)
\\ \nonumber &-
\sum_{n=0}^{\infty}
\sqrt{(n+1)(n+2)(n+3)}
\left(
c_n^*c_{n+3}
+c_{n+3}^*c_n
\right)
\Bigg]
+g_i(r)
\sum_{n=0}^{\infty}c_n^*c_n
+\frac{\sigma(r)}{\sqrt{2}}
\sum_{n=0}^{\infty}
\sqrt{n+1}
\left(
c_{n+1}^*c_n
+c_n^*c_{n+1}
\right)
\Bigg\}.
\end{align}

Ignoring the contribution coming from contraction terms, we have the vacuum expectation value of $:\hat p^ 2\hat g:$. We see that the expectation value of $:\hat p^ 2\hat g:$ differs from the expectation value of $(\hat p^ 2\hat g)_W$ by $\frac{\hbar^2}{2\sigma^2(r)}g_i(r)$. However, the expectation value of the normal ordered operator with the contraction for the vacuum is the same as for the Weyl ordered products of $\hat p^2 \hat g$.
The difference between the expectation values of the Weyl-ordered observable and the normal-ordered observable, with the contraction terms discarded, is given by $\langle\Psi|(\hat{p}^{2}\hat{g})_W|\Psi\rangle - \langle\Psi|:\hat{p}^{2}\hat{g}:|\Psi\rangle=\frac{\hbar^2}{2\sigma^2(r)} \langle\Psi|\hat{g}|\Psi\rangle$.
Thus, the two ordering prescriptions generally lead to different expectation values. When all contraction terms are retained, the reconstructed unsymmetrized product instead satisfies
$ \langle\Psi|(\hat{p}^{2}\hat{g})_W|\Psi\rangle -\langle\Psi|\left[:\hat{p}^{2}\hat{g}:+\Delta(\hat{p}^{2}\hat{g})\right]|\Psi\rangle=i\hbar\langle\Psi|\hat{p}|\Psi\rangle$.
Consequently, the expectation values of the Weyl-ordered and unsymmetrized products coincide for every admissible quantum state satisfying $\langle\hat{p}\rangle=0$, provided that the corresponding expectation values exist. This equality is therefore not restricted to the ground state, but also holds for arbitrary individual Hermite states and, more generally, for real superpositions of Hermite states with well-defined expectation values. As a particular example, we obtain the following expectation values for the reference state $|\phi_0\rangle$:

\begin{equation}
    \langle \phi_0 |: \hat p^2\hat g :|  \phi_0 \rangle=0\;, \quad 
    \langle \phi_0 |(\hat p^2\hat g)_W| \phi_0 \rangle =\frac{\hbar^2}{2\sigma^2(r)}g_i(r)\;, \quad
    \langle \phi_0 |:\hat p^2\hat g:+ \Delta (\hat p^2\hat g) | \phi_0 \rangle =\frac{\hbar^2}{2\sigma^2(r)}g_i(r).
\end{equation}

\bibliography{ref.bib}

\end{document}